\documentclass[12pt,a4paper]{article}
\usepackage[margin=1.06in]{geometry}
\usepackage{amsmath,amssymb,amsthm,mathtools}
\usepackage{microtype}
\usepackage[authoryear,round]{natbib}
\usepackage{xurl}
\usepackage[hidelinks]{hyperref}
\usepackage{booktabs}
\usepackage{enumitem}
\usepackage{needspace}
\usepackage{placeins}
\usepackage{tikz}

\usepackage{pgfplots}
\pgfplotsset{compat=1.18}
\definecolor{figblue}{RGB}{31,81,115}
\definecolor{figorange}{RGB}{157,75,27}
\definecolor{figgreen}{RGB}{48,111,94}
\pgfplotsset{
  marketaxis/.style={axis lines=left, axis line style={black!80},
    tick align=outside, tick style={black!75},
    tick label style={font=\footnotesize}, label style={font=\small},
    title style={font=\small, yshift=1pt},
    legend style={font=\footnotesize,draw=none,fill=none,cells={anchor=west},
      inner sep=1pt},
    legend cell align=left, samples=101, no markers,
    scaled ticks=false, yticklabel style={/pgf/number format/fixed,/pgf/number format/precision=3},
    clip=false, enlargelimits=false},
  figsolid/.style={figblue,very thick},
  figdash/.style={figorange,very thick,dashed},
  figdot/.style={figgreen,very thick,dashdotted},
  figguide/.style={black!55,densely dotted,thin},
}
\pgfmathdeclarefunction{figfee}{1}{\pgfmathparse{2*#1/(1+3*#1)}}
\pgfmathdeclarefunction{figbenefit}{1}{\pgfmathparse{3/8*(1-#1)^2}}
\pgfmathdeclarefunction{figshare}{1}{\pgfmathparse{(1-sqrt(8*max(3/32,min(27/128,#1))/3))/(3*sqrt(8*max(3/32,min(27/128,#1))/3)-1)}}
\pgfmathdeclarefunction{figprofit}{1}{\pgfmathparse{(1+#1)^2/(4*(1+3*#1))}}
\pgfmathdeclarefunction{figpersonal}{1}{\pgfmathparse{min(#1,27/128)*128/135}}
\pgfmathdeclarefunction{figbaseU}{2}{\pgfmathparse{max((1-#2)^2/8,(1-#2)^2/2-#1)}}
\pgfmathdeclarefunction{figaccessU}{3}{\pgfmathparse{max((1-#3)^2/8,(1-#3)^2/2-min(#1,#2))}}
\pgfmathdeclarefunction{fignetB}{1}{\pgfmathparse{(1-#1)^2/8+figbenefit(#1)^2*64/135}}
\pgfmathdeclarefunction{fignetA}{2}{\pgfmathparse{fignetB(#2)+ifthenelse(#1<figbenefit(#2),figbenefit(#2)-#1-(figbenefit(#2)^2-#1^2)*64/135,0)}}
\pgfmathdeclarefunction{figgainN}{1}{\pgfmathparse{fignetA(#1,figfee(figshare(#1)))-117/1280}}
\newtheorem{proposition}{Proposition}
\newtheorem{lemma}{Lemma}
\newcommand{\CS}{\mathrm{CS}}
\newcommand{\dd}{\mathrm{d}}
\title{Shopping Agents and the Monetization of Marketplaces}
\author{Peter Achim\thanks{Department of Economics, University of York. Email: \texttt{peter.achim@york.ac.uk}.}}
\begin{document}
\maketitle
\begin{abstract}
Independent shopping agents enable consumers to bypass sponsored placements while continuing to transact on a marketplace. We study how a marketplace that earns advertising revenue and transaction commissions responds to this change in shopping behavior. As comparison becomes more prevalent, the marketplace raises its common commission, increasing the prices paid by all consumers. When agents with a common adoption cost induce additional but incomplete comparison, every consumer is worse off, including those who adopt. The marketplace may exclude agents of intermediate effectiveness, yet accommodate sufficiently effective agents as it becomes able to recover revenue through transaction commissions. Commission regulation can restore the consumer benefits of agent access while inducing the marketplace to exclude a socially valuable technology.
\end{abstract}


\section{Introduction}

Shopping agents promise to make online shopping cheaper by comparing sellers' offers and purchasing from the lowest-priced seller. On online marketplaces, consumers typically encounter products through search results and recommendations, where sellers can pay for prominent placement. Such advertising is valuable because consumers often purchase from the offers they encounter first. Finding a better offer requires time and effort, and many consumers prefer the convenience of following a sponsored listing. Shopping agents can fundamentally change this behavior by making systematic price comparison inexpensive and accessible to a much larger population of consumers.

The emergence of independent shopping agents has important implications for how marketplaces earn their revenue. Marketplaces collect payments from sellers competing for sponsored placement and commissions on completed transactions. When consumers increasingly rely on shopping agents, sellers have less reason to pay for prominence, while purchases continue to generate transaction commissions. The marketplace can respond by adjusting its commissions, which affect sellers' prices and ultimately the savings consumers obtain from comparison. It can also determine whether independent agents are permitted to access its marketplace. The introduction of shopping agents therefore changes the incentives of consumers, sellers, and the marketplace simultaneously.

These developments have attracted considerable media attention. In November 2025, Amazon publicly requested that Perplexity remove Amazon from its Comet shopping experience \citep{amazonperplexity2025}. A month earlier, Walmart announced a partnership with OpenAI intended to enable purchases through ChatGPT \citep{walmartopenai2025}. In November 2026, Reuters reported continued differences in retailers' approaches to third-party agents and concerns about their implications for retail advertising \citep{reuters2026}. These examples illustrate how differently marketplaces are responding to independent shopping agents. They also raise a fundamental economic question. How do shopping agents affect marketplace pricing and consumer welfare, and what determines whether marketplaces are willing to accommodate them?

We study these questions in a model of marketplace advertising, transaction commissions, and consumer search. Building on \citet{barisaac2025}, sellers compete for a sponsored position through an advertising auction, while consumers can compare offers and purchase from the lowest-priced seller. Consumers differ in their costs of personal search, and an independent shopping agent offers comparison at a common cost. The marketplace chooses a transaction commission and decides whether to permit agents. Consumers' shopping decisions determine the composition of the marketplace's demand, which in turn determines its optimal commission and sellers' prices. This interaction links the adoption of shopping agents to the marketplace's pricing and access decisions.

The first result concerns how the marketplace responds to price comparison. When consumers follow sponsored listings, sellers compete for their attention through advertising bids, allowing the marketplace to extract their operating profits. When consumers compare prices, competition among sellers dissipates these profits, leaving transaction commissions as the marketplace's source of revenue. Raising the commission increases revenue from comparison purchases but reduces the profits sellers are willing to bid for sponsored placement. As more consumers compare, the marketplace therefore raises its commission, increasing both the lowest available price and the price paid by consumers following sponsorship. The marketplace's response to greater comparison weakens the competitive pressure that comparison creates among sellers.

This pricing response fundamentally changes the benefits of shopping agents. When agents are expensive, consumers continue shopping as before. At intermediate costs, cheaper agents induce more consumers to compare prices, prompting the marketplace to raise its commission. The increase continues until the private benefit of comparison equals the cost of delegation. Although consumers voluntarily adopt agents, every consumer becomes strictly worse off. Consumers who follow sponsorship pay higher prices, those who search personally face higher comparison prices, and those who use agents obtain the same utility as following sponsorship at the new equilibrium prices. As agents become cheaper, comparison expands and consumer welfare continues to fall. Once comparison becomes universal, the marketplace's commission stops increasing. Further reductions in agent costs then save shopping resources and can eventually restore consumer welfare. The effect of technological progress thus depends on whether agents expand price comparison or replace costly personal search.

The marketplace's incentive to permit agents is shaped by the same shift between revenue sources. Its optimized profit is strictly convex in the comparison share and reaches the same monopoly level when all consumers follow sponsorship and when all compare. As agents initially attract consumers away from sponsored listings, advertising revenue declines faster than commission revenue increases. With sufficiently widespread comparison, higher commissions allow the marketplace to recover its profit. A marketplace with little initial personal search therefore excludes agents of intermediate cost, while sufficiently effective agents become profitable to accommodate. The initial prevalence of personal search determines whether exclusion is profitable and how extensively comparison must spread before the marketplace benefits from allowing agents.

The relationship between private incentives and welfare reveals a further consequence of this adjustment. Under unrestricted commissions, whenever the marketplace strictly prefers exclusion, exclusion is also socially efficient. The agents would induce partial comparison, making every consumer worse off and reducing total welfare. Yet the marketplace can prefer access while agents continue to reduce total welfare. Commission revenue can recover sufficiently to make accommodation profitable even as consumers bear the costs of higher prices. A marketplace may therefore allow a technology whose adoption is socially inefficient. Its decision depends on the revenue it can recover from comparison shoppers, while the welfare calculation also accounts for consumer surplus and the resources spent on shopping.

These findings raise the question of how commission regulation should interact with marketplace access decisions. A regulator can restrict transaction commissions and require the marketplace to permit independent agents. The optimal policy must account for two sources of inefficiency. Commissions raise product prices above marginal cost, while consumers expend resources on personal search that may exceed the social benefit of comparison. Under conventional shopping, the welfare-maximizing commission can consequently be strictly positive because it discourages excessive search. When agents become sufficiently inexpensive, the optimal policy switches to zero commissions and mandatory access, allowing all consumers to compare at marginal-cost prices while economizing on shopping resources. We characterize the critical agent cost separating these two policies and show that partial agent diffusion cannot improve upon both alternatives. The two regulatory instruments interact because restricting commissions also changes the marketplace's incentive to accommodate agents. A sufficiently tight commission cap can make exclusion privately attractive precisely when access would increase welfare. The optimal policy therefore coordinates commission restrictions with access requirements.

\paragraph{Related literature.}

Our closest antecedent is \citet{barisaac2025}, who study how marketplaces monetize steering through advertising auctions and transaction commissions. Their analysis establishes the trade-off between these revenue sources as the composition of marketplace demand changes. We introduce endogenous personal search, adoption of independent shopping agents, and the marketplace's control over agent access. Consumers' ability to circumvent sponsored placement responds to the commission, and the marketplace adjusts that commission as shopping behavior changes. This feedback determines the welfare consequences of adoption and the marketplace's incentive to permit the technology. It also connects the monetization of steering to the design of commission and access regulation.

Our welfare results relate to the literature on information and shopping externalities. \citet{andersonrenault2000} show how improvements in consumer information can induce price responses that harm other consumers, while \citet{armstrong2015} surveys externalities between consumers with different shopping behavior. Particularly close are \citet{edelmanwright2015}, who study how intermediation can generate excessive adoption and higher retail prices, and \citet{ronayne2021}, who examines how price-comparison services can increase retail prices through commissions. Related research on sponsored placement and marketplace steering includes \citet{armstrongzhou2011} and \citet{tehwright2022}, who analyze how payments for prominence and transaction commissions influence market outcomes. \citet{anderson2011} studies advertising avoidance in media markets, where consumer avoidance affects the advertising burden on those who remain. In our setting, the adoption of a comparison technology changes the marketplace's optimal transaction commission and hence the prices faced by all consumers.

Research on agent-mediated commerce examines how independent agents affect transaction costs, product visibility, and market design. \citet{shahidi2025} discuss the broader implications of shopping agents for transactions and marketplace organization, while \citet{zhao2026} study agent access and ranking incentives. We focus on independent agents that bypass sponsored placement while continuing to transact through the marketplace. This arrangement connects the diffusion of shopping agents to the marketplace's existing revenue model and determines its incentives to accommodate the technology. The resulting equilibrium provides a basis for evaluating the welfare consequences of agent adoption and the optimal combination of commission regulation and access requirements.

\section{Model}
\label{sec:model}

We build on \citet{barisaac2025}, who study how a marketplace monetizes consumer steering through advertising auctions and transaction commissions. We introduce endogenous personal search, independent shopping agents, and the marketplace's control over agent access.

\paragraph{Market environment.}
A monopoly marketplace intermediates transactions between a unit mass of consumers and $n\geq3$ sellers producing a homogeneous good at constant marginal cost $c>0$. The marketplace displays sellers' offers, one of which occupies a sponsored position. Each seller posts a single price applicable to all consumers, and all transactions take place on the marketplace. With at least three sellers, allocating one sponsored position leaves at least two sellers competing for price-comparison demand.

\paragraph{Consumer preferences.}
Consumers have identical quasilinear preferences $u(y)+\ell$, where $y\geq0$ is the quantity purchased and $\ell$ is numeraire consumption. Normalize $u(0)=0$. The function $u$ is strictly concave and differentiable, with $u'(0)=\bar p>c$ and marginal utility strictly decreasing to zero at a finite satiation quantity $\bar y$. Consumers have sufficient numeraire to finance their purchases and shopping costs. At price $p$, a consumer chooses her quantity according to
\begin{equation}
D(p)=\arg\max_{y\in[0,\bar y]}\{u(y)-py\}
=\begin{cases}
(u')^{-1}(p), & 0<p<\bar p,\\
\bar y, & p=0,\\
0, & p\geq\bar p.
\end{cases}
\label{eq:individualdemand}
\end{equation}

We assume that demand is three times continuously differentiable on $[c,\bar p)$, with $D'(p)<0$, and log-concave,
\[
D(p)D''(p)\leq D'(p)^2.
\]
For marginal cost $z\in[c,\bar p)$, define the monopoly price
\[
P(z)=\arg\max_{p\in[z,\bar p]}(p-z)D(p).
\]
Log-concavity ensures that $P(z)$ is unique and twice continuously differentiable, with pass-through $0<P'(z)\leq1$. Write 
\[
p^m=P(c),\qquad m=p^m-c,\qquad \text {and } \qquad M=mD(p^m)
\]
for the monopoly price, markup, and profit at marginal cost $c$, respectively.

We impose a second restriction on the curvature of industry profit evaluated at the monopoly price facing a cost surcharge $t$,
\begin{equation}
\frac{\dd^2}{\dd t^2}
\big[(P(c+t)-c)D(P(c+t))\big]<0,
\qquad 0<t<m.
\label{eq:curvature}
\end{equation}
Together with log-concavity, this ensures a unique optimal marketplace commission for each comparison share.

\paragraph{Personal search.}
Consumers differ in their resource costs $k\geq0$ of comparing sellers' offers. Each consumer privately observes her cost, drawn from a common continuous cumulative distribution function $H$ on the nonnegative half-line, with $H(0)=0$. Before prices are posted, a consumer can acquire comprehensive comparison capability at cost $k$. She then observes all sellers' prices and purchases from a seller offering the lowest price. A consumer who does not acquire comparison capability follows the sponsored listing. Both choose their purchase quantities according to \eqref{eq:individualdemand}.

\paragraph{Shopping agents and adoption.}
An independent shopping agent can retrieve sellers' offers, compare prices, and purchase from a lowest-price seller on the consumer's behalf. The agent follows the consumer's instructions, receives no payments for promoting sellers, and completes purchases through the marketplace. Consumers can adopt the agent at a common resource cost $k_A\geq0$.

Each consumer chooses a shopping method $\chi\in\{\mathrm S,\mathrm P,\mathrm A\}$, corresponding to following sponsorship, searching personally, or adopting an agent. The respective costs are $0$, $k$, and $k_A$. Agent adoption is feasible only when the marketplace permits access. Denote the masses of personal searchers and agent adopters by $x_P$ and $a$, respectively. The total comparison share is $x=x_P+a$, leaving $1-x$ consumers following sponsorship. Under access, a consumer can compare offers at resource cost $\min\{k,k_A\}$.

\paragraph{Marketplace instruments.}
The marketplace earns revenue from sponsored placement and transaction commissions. It allocates the sponsored position through a second-price auction. Sellers submit nonnegative bids $(\beta_i)_{i=1}^n$, the highest bidder wins, and the winner pays the second-highest bid. Ties are resolved uniformly at random. The auction payment is fixed once the sponsored position has been allocated.

The marketplace also charges a common ad-valorem commission $f\in[0,1)$ on all sales. A seller charging price $p$ receives $(1-f)p$ per unit. The commission is independent of the consumer's shopping method and the seller's sponsorship status, including through rebates. This structure reflects the use of category-based referral fees alongside separately purchased advertising in online retail \citep{amazonfees,walmartfees,amazonads,walmartads}. The common commission and sponsored-placement auction determine the trade-off between advertising and transaction revenue.

The marketplace also decides whether independent shopping agents can access its infrastructure. It can permit or block agents at no cost. Blocking removes the option of delegation, while consumers remain free to compare offers through personal search.

\begin{figure}[t]
\centering
\begin{tikzpicture}[x=2.32cm,font=\small]
    \draw[->,thick] (-0.43,0) -- (5.48,0);
    \foreach \x/\stage in {
        0/{Marketplace\\access\\$\{\text{allow},\text{block}\}$},
        1/{Consumer\\shopping\\$\chi,\ x$},
        2/{Marketplace\\commission\\$f$},
        3/{Advertising\\auction\\$(\beta_i)_{i=1}^{n}$},
        4/{Seller\\pricing\\$(p_i)_{i=1}^{n}$},
        5/{Purchases\\and payoffs}}
    {
        \draw[thick] (\x,0.08) -- (\x,-0.08);
        \node[below=4pt,align=center,inner sep=1pt] at (\x,0) {\stage};
    }
\end{tikzpicture}
\caption{Timing of the game. The access choice is omitted before agents become available and when access is mandated.}
\label{fig:timeline}
\end{figure}
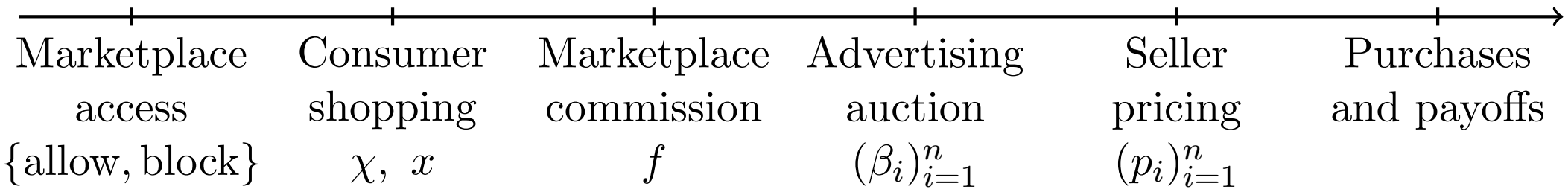

\paragraph{Timing and information.}
Figure~\ref{fig:timeline} summarizes the game. The marketplace first decides whether to permit agents when access is discretionary. Consumers then choose their shopping methods. The marketplace observes the aggregate comparison share $x$ and sets its commission. Sellers bid for sponsorship and, after the winner is announced, simultaneously choose nonnegative prices $(p_i)_{i=1}^n$. Consumers observe prices according to their shopping methods, select sellers, and choose quantities. Comparison demand is divided equally among sellers tied at the lowest price.

All primitives and the distribution of personal search costs are common knowledge, while individual costs are private. The access decision, comparison share, commission, and sponsorship allocation are publicly observed. Consumers anticipate subsequent commissions and prices when choosing their shopping methods. The marketplace adjusts its commission to the established comparison population before sellers set prices.

\paragraph{Payoffs and welfare.}
A consumer purchasing quantity $y$ at price $p$ obtains $u(y)-py$ less the resource cost of her chosen shopping method, after normalizing initial numeraire wealth. Her gross indirect surplus is
\begin{equation}
S(p)=\max_{y\in[0,\bar y]}\{u(y)-py\}
=\int_p^{\bar p}D(z)\,\dd z,
\qquad p\in[0,\bar p].
\label{eq:surplus}
\end{equation}
Seller $i$ earns $[(1-f)p_i-c]Q_i-\omega_i$, where $Q_i$ is its quantity sold and $\omega_i$ is its auction payment, equal to zero for losing bidders. The marketplace maximizes advertising receipts plus transaction commissions.

Consumer welfare is aggregate consumption surplus net of personal search and agent adoption costs. Total welfare adds sellers' net profits and marketplace profit. Advertising payments and commissions are transfers. Gross total welfare is measured before deducting shopping resource costs.

\paragraph{Regulation.}
We consider a regulator that can restrict the marketplace's transaction commission and require access for independent shopping agents. The regulator chooses a commission cap $\bar f\in[0,1]$, imposing $f\leq\bar f$, and decides whether to mandate access. These policies are set before the game in Figure~\ref{fig:timeline}. The case $\bar f=1$ leaves the commission unrestricted.

Under mandatory access, consumers can adopt agents regardless of the marketplace's preferences. When access is discretionary, the marketplace retains its decision to permit or block agents. The regulator maximizes total welfare, accounting for consumption, production, and the resource costs of personal search and agent adoption. It anticipates the equilibrium shopping decisions, commissions, and seller prices induced by its policy.

\paragraph{Equilibrium.}
We study perfect Bayesian equilibrium and characterize outcomes by backward induction. We focus on the pure-strategy pricing continuation in which the sponsored seller charges its monopoly price at effective marginal cost, while non-sponsored sellers charge effective marginal cost. Sellers bid their incremental value of sponsorship in the auction. At zero or full comparison, we select the continuous extension of these prices from interior comparison shares.\footnote{The endpoint selection determines the offers available to an atomistic consumer deviating to a shopping method with zero aggregate demand.} At prohibitive commissions, all sellers charge effective marginal cost, resulting in zero sales and auction bids.

Consumers choose shopping methods to maximize expected utility given their private search costs and anticipated continuation outcomes. Equilibrium requires these choices to generate the aggregate comparison share anticipated by consumers and observed by the marketplace. Indifferent consumers may choose different shopping methods. We characterize equilibrium under each access decision and then determine the marketplace's optimal access policy. Uniqueness refers to aggregate outcomes under the specified seller continuation.

\section{Equilibrium}
\label{sec:marketplace}

We solve the game by backward induction. Sellers' pricing and bidding decisions determine the marketplace's revenue from sponsorship and transaction commissions for a given comparison share. We then characterize its optimal commission, determine how consumers choose personal search and agent adoption in anticipation of that commission, and solve the marketplace's access decision. Throughout this section commissions are unrestricted.

\subsection{Seller behavior}
\label{sec:pricing}

We first consider sellers' decisions, taking as given the marketplace's commission and the share of consumers who compare offers. After the sponsorship auction, each seller chooses a posted price to maximize operating profit, taking rival prices and its sponsorship status as given. At the preceding auction stage, each seller chooses its bid to maximize expected profit net of its advertising payment; the willingness to pay depends on the operating-profit advantage of winning sponsorship. We solve the pricing problem first to establish that value, and then determine the auction outcome.

\paragraph{Seller demand.}
Let $s\in\{1,\ldots,n\}$ denote the index of the sponsored seller, $\mathbf p=(p_1,\ldots,p_n)$ the vector of posted prices, and $p_{\min}=\min_j p_j$. Write $\theta_i(\mathbf p)$ for seller $i$'s share of comparison shoppers: it is zero unless $p_i=p_{\min}$, in which case it equals the reciprocal of the number of sellers charging $p_{\min}$. Non-searching shoppers select $s$, while comparison shoppers select a lowest-price offer. Each consumer then chooses her quantity according to \eqref{eq:individualdemand}. Integrating these choices over the unit mass of consumers yields seller $i$'s demand,
\begin{equation}
 Q_i(\mathbf p,x;s)=\big[(1-x)\mathbf 1\{i=s\}
                   +x\theta_i(\mathbf p)\big]D(p_i).
 \label{eq:sellerdemand}
\end{equation}
Total market demand is consequently
\begin{equation}
 Q(\mathbf p,x;s)=\sum_{i=1}^n Q_i(\mathbf p,x;s)
                 =(1-x)D(p_s)+xD(p_{\min}).
 \label{eq:marketdemand}
\end{equation}
At a fixed price vector, the comparison share determines how consumers are distributed across sellers. We next establish how sellers set these prices once sponsorship has been allocated.

\paragraph{Seller pricing.}
For fixed $f$, $x$ and sponsored seller $s$, seller $i$ chooses $p_i\geq0$ to maximize operating profit
\begin{equation}
 \begin{aligned}
 \pi_i(\mathbf p,x;s)
 &=[(1-f)p_i-c]Q_i(\mathbf p,x;s)\\
 &=(1-f)(p_i-c-t)Q_i(\mathbf p,x;s),
 \end{aligned}
\end{equation}
where
\begin{equation}
 t=\frac{cf}{1-f}
 \label{eq:fee}
\end{equation}
is the effective-cost surcharge induced by the commission. Advertising payments are sunk at the pricing stage. Since the factor $1-f$ does not affect sellers' optimal prices, the pricing game is equivalent to one in which sellers face marginal cost $c+t$. Throughout the subsequent analysis we represent the marketplace's commission choice by the surcharge $t$, with $f=t/(c+t)$.

Consider a comparison share $x\in(0,1)$ and a surcharge $t<\bar p-c$. The non-sponsored sellers compete exclusively for comparison shoppers. Since at least two such sellers are present, Bertrand competition sustains a price equal to effective marginal cost, $c+t$. Given that another non-sponsored seller charges this price, a seller that raises its price loses all its demand, while a seller that undercuts earns a negative margin. The sponsored seller can earn a strictly positive operating profit by charging more than $c+t$ and serving non-searching shoppers. Matching the competitive price would yield zero operating profit, and undercutting would generate a loss on every sale. Its optimal price therefore solves
\[
 \max_{p_s\in[c+t,\bar p]} (1-f)(1-x)(p_s-c-t)D(p_s).
\]
The factors $1-f$ and $1-x$ are independent of $p_s$, so the sponsored seller charges the monopoly price associated with its effective marginal cost. The pricing game thus admits a pure-strategy equilibrium in which
\begin{equation}
 \begin{aligned}
 p_s=p_{\mathrm{S}}(t)&=\arg\max_{p\in[c+t,\bar p]}(p-c-t)D(p),\\
 p_i=p_{\mathrm{C}}(t)&=c+t,\qquad i\ne s.
 \end{aligned}
 \label{eq:pricing}
\end{equation}
The subscripts $\mathrm{S}$ and $\mathrm{C}$ identify the prices paid by non-searching and comparison shoppers, respectively. Both are posted prices available to all consumers. The sponsored seller charges a strictly higher price, $p_{\mathrm{S}}(t)>p_{\mathrm{C}}(t)$, reflecting the market power conferred by sponsorship.

At a given commission, neither price depends on the comparison share. An increase in the number of comparison shoppers reduces the size of the sponsored seller's captive market without changing the demand of each remaining non-searching shopper. The reduction in market size scales operating profit and leaves its optimal price unchanged. Similarly, a larger comparison population expands the market served by non-sponsored sellers without changing the outcome of Bertrand competition. To establish how prices respond to the commission, consider the sponsored seller's first-order condition,
\begin{equation}
 D(p_{\mathrm{S}})+(p_{\mathrm{S}}-c-t)D'(p_{\mathrm{S}})=0.
\end{equation}
Totally differentiating this condition with respect to $t$ yields
\[
 [2D'(p_{\mathrm{S}})+(p_{\mathrm{S}}-c-t)D''(p_{\mathrm{S}})]p_{\mathrm{S}}'(t)-D'(p_{\mathrm{S}})=0.
\]
Rearranging gives the sponsored seller's pass-through of the surcharge,
\begin{equation}
 p_{\mathrm{S}}'(t)=\frac{D'(p_{\mathrm{S}})}{2D'(p_{\mathrm{S}})+(p_{\mathrm{S}}-c-t)D''(p_{\mathrm{S}})}>0.
 \label{eq:pass}
\end{equation}
The numerator is negative because demand is decreasing, and the denominator is negative by the seller's second-order condition. The sponsored price therefore increases with the commission. The competitive price increases one-for-one with the surcharge, since $p_{\mathrm{C}}'(t)=1$.

The pricing equilibrium allocates non-searching shoppers to the sponsored seller and comparison shoppers equally among the $n-1$ non-sponsored sellers. The respective quantities are $Q_s=(1-x)D(p_{\mathrm{S}}(t))$ and $Q_i=xD(p_{\mathrm{C}}(t))/(n-1)$ for $i\ne s$. Aggregate sales are
\begin{equation}
 \widetilde Q(t,x)=(1-x)D(p_{\mathrm{S}}(t))+xD(c+t).
 \label{eq:quantity}
\end{equation}
At a given commission, an increase in the comparison share reallocates consumers toward sellers charging a lower price, increasing aggregate sales:
\[
 \frac{\partial\widetilde Q(t,x)}{\partial x}=D(p_{\mathrm{C}}(t))-D(p_{\mathrm{S}}(t))>0.
\]
This direct effect of comparison shopping on consumption will be useful when we evaluate the introduction of agents. Its equilibrium counterpart will also reflect the marketplace's commission response.

\paragraph{Advertising competition.}
Before the auction, all sellers are identical. A seller that wins sponsorship earns the operating profit associated with serving non-searching shoppers, while a losing seller earns zero. Each seller therefore values the sponsored position at
\begin{equation}
 V(t,x)=(1-x)(1-f)[p_{\mathrm{S}}(t)-c-t]D(p_{\mathrm{S}}(t)).
 \label{eq:auction}
\end{equation}
Since the advertising auction is a second-price auction, bidding this incremental value is a weakly dominant strategy given the pricing continuation. In the symmetric truthful-bidding equilibrium every seller bids $\beta_i=V(t,x)$, so the marketplace receives $V(t,x)$ and every seller earns zero net profit.

\begin{lemma}[Seller behavior]
\label{lem:sellers}
For any comparison share $x\in[0,1]$ and surcharge $t<\bar p-c$, the advertising and pricing equilibrium has the following properties (prices at $x=0,1$ are the continuous limits):
\begin{enumerate}
 \item The sponsored seller charges the monopoly price $p_{\mathrm S}(t)$ in \eqref{eq:pricing}; all non-sponsored sellers charge $p_{\mathrm C}(t)=c+t$. Both prices are independent of $x$ and satisfy
 \[
 p_{\mathrm S}(t)>p_{\mathrm C}(t),\qquad p_{\mathrm S}'(t)>0,\qquad p_{\mathrm C}'(t)=1.
 \]
 \item Aggregate sales are given by \eqref{eq:quantity} and are strictly increasing in the comparison share at a given surcharge.
 \item All sellers bid their incremental value of sponsorship $V(t,x)$. The marketplace receives auction revenue $V(t,x)$ and all sellers earn zero profit net of advertising payments.
\end{enumerate}
For $t\geq\bar p-c$, all sellers charge $c+t$ and bid zero; all sales and payoffs are zero.
\end{lemma}

For completeness, a surcharge $t\geq\bar p-c$ admits a continuation in which all sellers charge $c+t$ and bid zero. At these prices demand is zero, and a seller cannot obtain positive operating profit by lowering its price, since any price at which demand is positive lies below its effective marginal cost. Thus the selected continuation is specified for every feasible commission, including those that will be unprofitable for the marketplace.

Competition for sponsorship and competition for comparison shoppers thus have different consequences for the seller's profit. Winning the auction confers access to a population that does not compare prices, and losing the auction leaves the seller competing for demand with other equally efficient sellers. The auction transfers the value of this distinction to the marketplace. An extra comparison shopper reduces the value of sponsorship even when all posted prices are held fixed. We next examine how the marketplace responds through its other instrument, the transaction commission.

\subsection{Marketplace pricing}
\label{sec:commissions}

We now consider the marketplace's pricing decision, taking the comparison share $x$ as given. Its control is the common ad-valorem commission $f$, equivalently the surcharge $t=cf/(1-f)$; its objective is to maximize advertising-auction receipts plus commissions on all transactions. The marketplace anticipates the seller prices and auction bids established above. We first express its objective as $R(t,x)$ and then ask how the profit-maximizing commission changes with the share of comparison shoppers.

The marketplace's profit is the sum of advertising receipts and commissions on purchases by non-searching and comparison shoppers:
\begin{align}
 R(t,x)&=V(t,x)+f(1-x)p_{\mathrm S}(t)D(p_{\mathrm S}(t))
       +fxp_{\mathrm C}(t)D(p_{\mathrm C}(t))\nonumber\\
 &= (1-x)[p_{\mathrm S}(t)-c]D(p_{\mathrm S}(t))+xtD(c+t)\nonumber\\
 &= (1-x)R_{\mathrm S}(t)+xR_{\mathrm C}(t),
 \label{eq:revenue}
\end{align}
where the second equality follows from substituting \eqref{eq:auction} and using $f(c+t)=t$, and where
\begin{equation}
 \begin{aligned}
 R_{\mathrm S}(t)&=[p_{\mathrm S}(t)-c]D(p_{\mathrm S}(t)),\\
 R_{\mathrm C}(t)&=tD(c+t).
 \end{aligned}
 \label{eq:AB}
\end{equation}
The functions $R_{\mathrm S}$ and $R_{\mathrm C}$ measure the marketplace's revenue per non-searching and comparison shopper, respectively. On sponsored sales, auction receipts and commissions together exhaust the difference between expenditure and production costs. On comparison sales, competition eliminates seller operating profits and the marketplace earns revenue exclusively through the commission. Since prices at a given surcharge are independent of the comparison share, so are these two revenue functions. The marketplace chooses its commission to solve
\[
 \max_{t\geq0}\{(1-x)R_{\mathrm S}(t)+xR_{\mathrm C}(t)\},
\]
where both revenue functions are zero for $t\geq\bar p-c$ in the selected zero-sales continuation described in the appendix. To understand the solution, we first examine the commission that would maximize revenue from each group separately.

Consider non-searching shoppers. Since the marketplace captures the entire industry profit on their purchases, its preferred price is the one that maximizes the profit of a vertically integrated monopolist. By Lemma~\ref{lem:sellers}, the sponsored seller charges $P(c+t)$, so a zero commission implements $p^m$. Differentiating revenue per non-searching shopper gives
\begin{align}
 R_{\mathrm S}'(t)&=[D(p_{\mathrm S})+(p_{\mathrm S}-c)D'(p_{\mathrm S})]p_{\mathrm S}'(t)\nonumber\\
 &=tD'(p_{\mathrm S})p_{\mathrm S}'(t),
 \label{eq:margins}
\end{align}
where the second equality follows from the sponsored seller's first-order condition. Since $D'<0$ and $p_{\mathrm S}'>0$, revenue from non-searching shoppers is strictly decreasing for $0<t<\bar p-c$. The marketplace maximizes revenue from these shoppers at a zero commission and extracts the resulting monopoly profit $M$ entirely through the auction. A positive commission raises the sponsored price above $p^m$, reducing the total rent available for extraction. The associated reduction in auction revenue exceeds the commission revenue obtained on sponsored sales.

Consider next comparison shoppers. Their price is $p_{\mathrm C}(t)=c+t$, so the surcharge determines both the markup above production cost and the revenue the marketplace obtains per unit sold. Differentiating revenue per comparison shopper yields
\begin{equation}
 R_{\mathrm C}'(t)=D(c+t)+tD'(c+t).
\end{equation}
The first term measures additional commission revenue on existing sales, and the second measures revenue lost through the reduction in quantity. Maximizing $tD(c+t)$ over $t$ is equivalent to choosing the markup of a vertically integrated monopolist. The marketplace therefore maximizes revenue from comparison shoppers at $t=m$, where $p_{\mathrm C}(m)=p^m$ and it obtains monopoly profit $M$ entirely through commissions. The two revenue functions have distinct unique maxima:
\begin{equation}
 R_{\mathrm S}(0)=R_{\mathrm C}(m)=M,\qquad
 \begin{aligned}
 R_{\mathrm S}(t)&<M &&(t>0),\\
 R_{\mathrm C}(t)&<M &&(t\ne m).
 \end{aligned}
 \label{eq:endpoints}
\end{equation}
With a common commission, these two revenue objectives give rise to a monetization conflict. Increasing the commission from zero enables the marketplace to extract rent from comparison shoppers while reducing the rent available from non-searching shoppers. Since any surcharge above $m$ yields less revenue from both groups than $m$, the marketplace can restrict its choice to $[0,m]$.

The objective is continuous on this compact interval, so an optimum exists for every comparison share. To determine whether the marketplace chooses an interior surcharge when the two groups coexist, differentiate its profit with respect to $t$:
\begin{equation}
 R_t(t,x)=(1-x)R_{\mathrm S}'(t)+xR_{\mathrm C}'(t).
\end{equation}
At the boundaries of the choice set,
\begin{align}
 R_t(0,x)&=xD(c)>0,\\
 R_t(m,x)&=(1-x)R_{\mathrm S}'(m)<0
\end{align}
for every $x\in(0,1)$. Starting from zero, a small commission generates a first-order gain on comparison sales while the loss of sponsored revenue is of second order, because the sponsored price initially maximizes industry profit. Starting from $m$, a small commission reduction increases revenue from non-searching shoppers to first order, while the loss on comparison sales is of second order. Thus every optimal surcharge lies strictly between zero and $m$ when both groups are present.

By \eqref{eq:curvature}, $R_{\mathrm S}''(t)<0$, and log-concavity gives $R_{\mathrm C}''(t)<0$ for $0<t<m$. Hence the objective is strictly concave on $[0,m]$, and the optimum $T(x)$ is unique. At an interior share the first-order condition is
\begin{equation}
 -(1-x)R_{\mathrm S}'(T(x))=xR_{\mathrm C}'(T(x)).
 \label{eq:foc}
\end{equation}
The left-hand side is the aggregate marginal revenue lost on non-searching shoppers; the right-hand side is the aggregate marginal revenue gained on comparison shoppers. The marginal gain $R_{\mathrm C}'(t)$ is positive below $m$ by strict concavity and $R_{\mathrm C}'(m)=0$. To determine how the marketplace adjusts the surcharge, totally differentiate the first-order condition $R_t(T(x),x)=0$ with respect to $x$:
\[
 R_{tt}(T(x),x)T'(x)+R_{\mathrm C}'(T(x))-R_{\mathrm S}'(T(x))=0.
\]
Rearranging gives
\begin{equation}
 T'(x)=\frac{R_{\mathrm C}'(T(x))-R_{\mathrm S}'(T(x))}{-(1-x)R_{\mathrm S}''(T(x))-xR_{\mathrm C}''(T(x))}>0.
 \label{eq:Tprime}
\end{equation}
A larger comparison population increases the marginal value of commission revenue and reduces the marginal sacrifice of sponsored revenue. The marketplace therefore raises its commission. Continuity of the objective and uniqueness of the optimum imply continuity at both endpoints, where $T(0)=0$ and $T(1)=m$.

\begin{lemma}[Marketplace pricing]
\label{lem:marketplace}
\label{prop:commission}
For the revenue functions in \eqref{eq:AB}, the following properties hold for every comparison share $x\in[0,1]$:
\begin{enumerate}
 \item Revenue per non-searching shopper is uniquely maximized at zero, and revenue per comparison shopper at $m$. Both maxima equal $M$.
 \item The optimal surcharge $T(x)$ is unique, continuous and strictly increasing on $[0,1]$, with $T(0)=0$, $T(1)=m$. It is interior and continuously differentiable for $0<x<1$, and satisfies \eqref{eq:foc} and \eqref{eq:Tprime}.
 \item Both posted prices increase strictly with $x$. At any interior share,
 \begin{equation}
 p_{\mathrm C}(T(x))<p^m<p_{\mathrm S}(T(x)).
 \label{eq:order}
 \end{equation}
\end{enumerate}
\end{lemma}

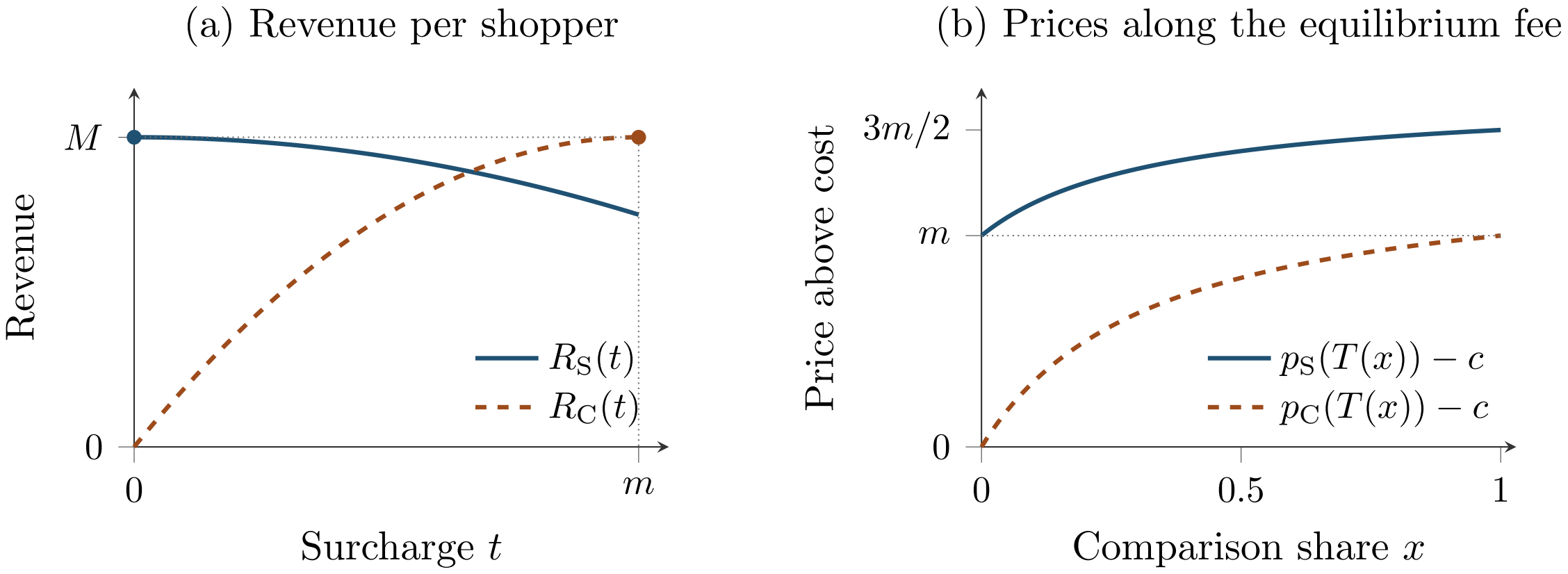
\begin{figure}[t]
\centering
\begin{minipage}[t]{0.48\textwidth}
\centering
\begin{tikzpicture}
\begin{axis}[marketaxis,width=0.89\linewidth,height=5.0cm,
 title={(a) Revenue per shopper},xlabel={Surcharge $t$},ylabel={Revenue},
 xmin=0,xmax=0.53,ymin=0,ymax=0.29,
 xtick={0,0.5},xticklabels={$0$,$m$},
 ytick={0,0.25},yticklabels={$0$,$M$},
 legend pos=south east]
 \addplot[figsolid,domain=0:0.5] {(1-x^2)/4};\addlegendentry{$R_{\mathrm S}(t)$}
 \addplot[figdash,domain=0:0.5] {x*(1-x)};\addlegendentry{$R_{\mathrm C}(t)$}
 \addplot[figguide,forget plot] coordinates {(0,0.25)(0.5,0.25)(0.5,0)};
 \addplot[only marks,mark=*,mark size=1.8pt,figblue,forget plot] coordinates {(0,0.25)};
 \addplot[only marks,mark=*,mark size=1.8pt,figorange,forget plot] coordinates {(0.5,0.25)};
\end{axis}
\end{tikzpicture}
\end{minipage}\hfill
\begin{minipage}[t]{0.48\textwidth}
\centering
\begin{tikzpicture}
\begin{axis}[marketaxis,width=0.89\linewidth,height=5.0cm,
 title={(b) Prices along the equilibrium fee},xlabel={Comparison share $x$},
 ylabel={Price above cost},xmin=0,xmax=1.03,ymin=0,ymax=0.85,
 xtick={0,0.5,1},ytick={0,0.5,0.75},yticklabels={$0$,$m$,$3m/2$},
 legend pos=south east]
 \addplot[figsolid,domain=0:1] {(1+figfee(x))/2};\addlegendentry{$p_{\mathrm S}(T(x))-c$}
 \addplot[figdash,domain=0:1] {figfee(x)};\addlegendentry{$p_{\mathrm C}(T(x))-c$}
 \addplot[figguide,forget plot] coordinates {(0,0.5)(1,0.5)};
\end{axis}
\end{tikzpicture}
\end{minipage}
\caption{The monetization conflict and the commission response (linear demand, $\bar p-c=1$). The two revenue sources are maximized at different surcharges in panel (a). As comparison becomes more prevalent, the optimal surcharge rises, increasing both prices in panel (b). The horizontal reference is the monopoly markup $m=p^m-c$.}
\label{fig:monetization}
\end{figure}

The commission response changes the economic role of the marketplace's two instruments. Figure~\ref{fig:monetization}(a) illustrates their conflicting marginal incentives. In a market dominated by consumers who follow sponsorship, raising the commission is costly because the higher sponsored price reduces the profit for which sellers compete. A new comparison shopper changes that calculation: a positive fee makes it possible to earn revenue on a sale that would otherwise generate neither an advertising payment nor a commission. As more consumers compare, this benefit receives greater weight in the marketplace's pricing decision.

Panel (b) shows why improved access to information has a different implication here from a reduction in search costs in a market with fixed intermediation fees. The cheapest available price increases even though competition among non-sponsored sellers remains as intense as before. Their effective marginal cost is set partly by the marketplace. Consumers who continue following the sponsored listing also pay more, through the sponsored seller's pass-through of the higher fee. The marketplace loses some control over the identity of the seller chosen by consumers while retaining control over the cost of reaching them. This distinction between control of seller selection and control of the transaction infrastructure is central to the interpretation of the mechanism.

\begin{figure}[t]
\centering
\begin{tikzpicture}
\begin{axis}[marketaxis,width=0.81\textwidth,height=6.0cm,
 xlabel={Comparison share $x$},ylabel={Revenue per consumer},
 xmin=0,xmax=1.02,ymin=0,ymax=0.28,xtick={0,0.3333333,0.5,1},xticklabels={$0$,$x_R$,$1/2$,$1$},
 ytick={0,0.1,0.2,0.25},yticklabels={$0$,$0.10$,$0.20$,$M$},legend style={at={(0.97,0.49)},anchor=east}]
 \addplot[figsolid,domain=0:1] {figprofit(x)};\addlegendentry{Total revenue}
 \addplot[figdash,domain=0:1] {(1-x)*(1-figfee(x))^2/(4*(1+figfee(x)))};\addlegendentry{Auction revenue}
 \addplot[figdot,domain=0:1] {figprofit(x)-(1-x)*(1-figfee(x))^2/(4*(1+figfee(x)))};\addlegendentry{Commission revenue}
 \addplot[figguide,forget plot] coordinates {(0.3333333,0)(0.3333333,0.2222222)};
\end{axis}
\end{tikzpicture}
\caption{The changing sources of marketplace revenue along the optimal commission response (linear demand, $c=1$, $\bar p=2$). Advertising receipts are the auction payment in \eqref{eq:auction}; commission receipts include transactions by both shopping populations. The marketplace initially obtains all revenue through sponsorship and ultimately obtains all revenue through commissions.}
\label{fig:revenuemix}
\end{figure}
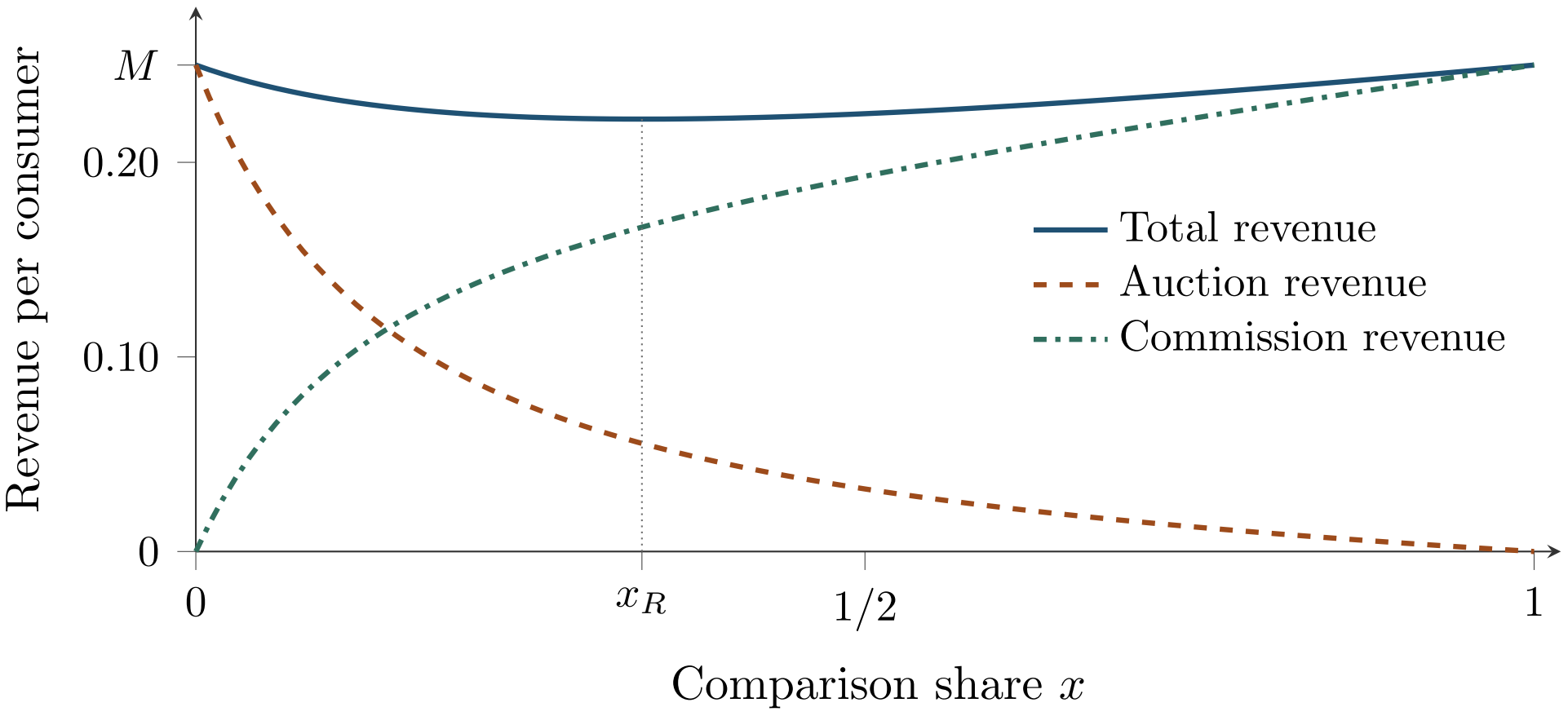

The distinction also matters for the composition of revenue. Figure~\ref{fig:revenuemix} decomposes the marketplace's receipts into actual advertising and commission payments in the linear-demand example. Advertising receipts decline for two reasons. The audience for sponsorship contracts, and the increasing commission reduces the operating profit the winner can obtain from each remaining member of that audience. Both effects reduce the value of the auction. The commission is paid on transactions by both groups, so its growing importance should not be attributed exclusively to sales initiated by comparison shoppers. In the figure, commission revenue eventually replaces all of the lost advertising revenue, but the transition entails a reduction in total receipts. A marketplace can therefore remain an important transaction intermediary despite a substantial decline in the value of its advertising inventory.

The decomposition suggests a useful empirical distinction. A decline in advertising revenue alone measures neither the loss in marketplace profit nor the gains to consumers from independent shopping. These depend on the extent to which the marketplace can earn revenue through other instruments. Our model predicts rising referral fees and declining sponsorship rents as comparison becomes more prevalent, holding product demand and the available fee instruments fixed. The amount of commission revenue, unlike the fee itself, also depends on quantities and the prices of the transactions to which the fee applies. Figure~\ref{fig:revenuemix} illustrates one admissible demand specification rather than asserting a general monotone path for those receipts.

\paragraph{Example:}
Consider the \textit{power-demand} family
\begin{equation}
D(p)=(\bar p-p)^r,\qquad 0\leq p\leq\bar p,\quad r>0.
\label{eq:power}
\end{equation}
It satisfies both demand restrictions for every $r>0$, with linear demand at $r=1$. Write $\bar v=\bar p-c$ and $\eta=r/(r+1)$. Define $\gamma=\eta^r$ and $\rho=\eta^{r+1}$, the ratios of demand and gross consumer surplus, respectively, at the sponsored and comparison prices. The sponsored price and the residual demand at each price satisfy
\begin{equation}
 p_{\mathrm{S}}(t)=\bar p-\eta(\bar v-t),\qquad
 \bar p-p_{\mathrm{C}}(t)=\bar v-t.
\end{equation}
In particular, $m=\bar v/(r+1)$ and $M=\bar v^{r+1}\gamma/(r+1)$. The revenue functions become
\begin{equation}
 R_{\mathrm{S}}(t)=\gamma(\bar v-t)^r[(1-\eta)\bar v+\eta t],\qquad R_{\mathrm{C}}(t)=t(\bar v-t)^r.
\end{equation}
Write $J(x)=(1-x)\rho+x$. The marketplace's objective becomes
\begin{equation}
 R(t,x)=(\bar v-t)^r\left[\frac{(1-x)\gamma\bar v}{r+1}+J(x)t\right].
 \label{eq:Rpower}
\end{equation}
Differentiating the revenue functions gives
\[
 R_{\mathrm S}'(t)=-(r+1)\rho t(\bar v-t)^{r-1},\qquad
 R_{\mathrm C}'(t)=(\bar v-t)^{r-1}[\bar v-(r+1)t].
\]
Substituting these derivatives into \eqref{eq:foc} and solving the resulting linear equation in $t$ yields
\begin{equation}
 T(x)=\frac{\bar v x}{(r+1)J(x)}.
 \label{eq:Tpower}
\end{equation}
The derivative $T'(x)=\bar v\rho/[(r+1)J(x)^2]$ is positive and decreases with $x$ because $J(x)$ is strictly increasing. Thus the commission responds most strongly to the introduction of comparison shopping in a market where it is initially rare. For linear demand ($r=1$), this gives $T(x)=2\bar v x/(1+3x)$.

\subsection{Consumer search and adoption}
\label{sec:search}

We now consider consumers' shopping decisions, taking sellers' pricing behavior and the marketplace's commission policy as given. Each consumer chooses whether to follow the sponsored listing, compare offers personally at her own cost $k$, or, if agents are permitted, delegate comparison at the common cost $k_A$. Her objective is to maximize consumption surplus net of the resources spent on comparison. Because the marketplace adjusts its commission to the aggregate comparison share, an equilibrium also requires consumers' individual choices to generate the share they anticipated.

At a surcharge $t$, following sponsorship yields surplus $S(p_{\mathrm S}(t))$, while comparing offers yields $S(c+t)$ before search costs. The private gain from comparison is therefore
\begin{equation}
\Delta(t)=S(c+t)-S(p_{\mathrm S}(t))=\int_{c+t}^{p_{\mathrm S}(t)}D(p)\,\dd p>0.
\label{eq:delta}
\end{equation}
The three available payoffs, with the agent option feasible only under access, are
\begin{equation}
\begin{aligned}
U_{\mathrm S}(t)&=S(p_{\mathrm S}(t)),\\
U_{\mathrm P}(k,t)&=S(c+t)-k,\\
U_{\mathrm A}(t,k_A)&=S(c+t)-k_A.
\end{aligned}
\label{eq:searchpayoffs}
\end{equation}
Without agents, consumers search personally when $k<\Delta(t)$. Under access, a consumer who compares uses whichever method costs less, personal search or delegation, and compares whenever that cost is below $\Delta(t)$. A distinctive case arises when $k_A=\Delta(t)$: consumers with $k>k_A$ are indifferent between adopting an agent and following sponsorship. Their aggregate choices can therefore support different comparison shares at the same surcharge. Formally, the comparison share consistent with optimal consumer behavior at $t$ belongs to
\begin{equation}
\mathcal X_A(t)=
\begin{cases}
\{H(\Delta(t))\},&\Delta(t)<k_A,\\
[H(k_A),1],&\Delta(t)=k_A,\\
\{1\},&\Delta(t)>k_A.
\end{cases}
\label{eq:adoption}
\end{equation}

The marketplace responds to the comparison share through its optimal surcharge $T(x)$, derived in Lemma~\ref{lem:marketplace}. The private gain from comparison falls as this surcharge rises. Indeed,
\begin{equation}
\Delta'(t)=-D(c+t)+D(p_{\mathrm S}(t))p_{\mathrm S}'(t)<0,
\label{eq:deltaprime}
\end{equation}
since the sponsored price responds less than one-for-one to the surcharge and demand is greater at the comparison price. Define the private benefit of comparison after the marketplace's fee response by
\begin{equation}
B(x)=\Delta(T(x)).
\label{eq:B}
\end{equation}
Because $T(x)$ increases with comparison, $B(x)$ is continuous and strictly decreasing. More consumers comparing induces a higher commission, which reduces the incentive for any additional consumer to compare. This feedback determines the equilibrium.

Without agents, the comparison share $b=x^{\mathrm B}$ is the unique solution of the consumer-choice consistency condition
\begin{equation}
b=H(B(b)),\qquad t^{\mathrm B}=T(b).
\label{eq:baseline}
\end{equation}
Existence and uniqueness follow because $H(B(x))$ is continuous and weakly decreasing in $x$. The equilibrium accommodates the boundary cases $b=0$ and $b=1$. If agents are blocked, this conventional-shopping equilibrium prevails.

Under access, the adoption cost $k_A$ determines whether consumers have an incentive to expand comparison beyond $b$. If $k_A\geq B(b)$, agents add no profitable shopping option at the baseline surcharge, so comparison remains unchanged. If $k_A\leq B(1)$, even the commission associated with universal comparison leaves agents sufficiently attractive for everyone to compare. Between these bounds, the comparison share must lie strictly between $b$ and one. At such a share, the consumers attracted away from sponsorship must be indifferent between sponsorship and delegation, so equilibrium requires
\begin{equation}
B(x^{\mathrm U})=k_A,\qquad t^{\mathrm U}=\Delta^{-1}(k_A).
\label{eq:partial}
\end{equation}
The strict decline of $B$ makes this share unique. We can therefore state the complete equilibrium in terms of the cost of using an agent.

\begin{proposition}[Agent adoption and marketplace pricing]
\label{prop:search}
There exists an equilibrium with uniquely determined aggregate shopping choices, marketplace commission, and seller prices. Without agents, the comparison share $b$ and marketplace surcharge $t^{\mathrm B}$ are determined by \eqref{eq:baseline}. When agents are available at cost $k_A$, the equilibrium is characterized as follows:
\begin{enumerate}
\item[(i)] If $k_A\geq B(b)$, no consumer adopts an agent. The comparison share remains $b$, and the marketplace charges $t^{\mathrm U}=t^{\mathrm B}$.

\item[(ii)] If $B(1)<k_A<B(b)$, agents induce partial diffusion. The equilibrium comparison share $x^{\mathrm U}$ and marketplace surcharge $t^{\mathrm U}$ satisfy
\begin{equation}
B(x^{\mathrm U})=k_A,
\qquad
t^{\mathrm U}=\Delta^{-1}(k_A).
\label{eq:searchsolution}
\end{equation}
A share $H(k_A)$ searches personally, while $x^{\mathrm U}-H(k_A)$ adopts agents.
\item[(iii)] If $k_A\leq B(1)$, all consumers compare prices and the marketplace charges $t^{\mathrm U}=m$. A share $H(k_A)$ searches personally, while the remaining $1-H(k_A)$ adopts agents.
\end{enumerate}
In all three regimes, seller prices are determined by the equilibrium surcharge as characterized in Lemma~\ref{lem:sellers}.
\end{proposition}

The intermediate regime is driven by the marketplace's endogenous fee response. When the cost of delegation falls, more consumers want to compare, but the marketplace raises its commission as comparison expands. In equilibrium, the gross private benefit of comparison is driven down to the new agent cost, $B(x^{\mathrm U})=k_A$. Differentiating this condition gives
\begin{equation}
\frac{\dd x^{\mathrm U}}{\dd k_A}=\frac{1}{\Delta'(t^{\mathrm U})T'(x^{\mathrm U})}<0,
\qquad
\frac{\dd t^{\mathrm U}}{\dd k_A}=\frac{1}{\Delta'(t^{\mathrm U})}<0.
\label{eq:searchresponse}
\end{equation}
Cheaper agents therefore expand comparison while increasing the prices faced by both shoppers who compare and shoppers who follow sponsorship. Individual adoption is privately optimal at the resulting prices, even though aggregate adoption changes those prices.

Agent use and the expansion of comparison are distinct outcomes. Some adopters previously searched personally, so their use of an agent changes the resources spent on comparison without changing whether they compare offers. Other adopters would otherwise have followed sponsorship, and it is their switch into comparison that affects the marketplace's commission. This distinction is especially clear when $b=1$: agents can replace personal search, but total comparison, commissions, and product prices remain unchanged. Likewise, once an agent is cheap enough to induce universal comparison, further cost reductions affect only the choice and cost of comparison technology.

\begin{figure}[t]
\centering
\begin{tikzpicture}
\begin{axis}[marketaxis,width=0.81\textwidth,height=6.0cm,
 xlabel={Agent adoption cost $k_A$},ylabel={Consumer share},
 xmin=0,xmax=0.275,ymin=0,ymax=1.08,
 xtick={0,0.09375,0.2109375,0.27},xticklabels={$0$,$B(1)$,$B(b)$,{}},
 ytick={0,0.2,0.5,1},yticklabels={$0$,$b$,$1/2$,$1$},
 legend style={at={(0.98,0.96)},anchor=north east}]
 \fill[black!5] (axis cs:0.09375,0) rectangle (axis cs:0.2109375,1);
 \addplot[figguide,forget plot] coordinates {(0.09375,0)(0.09375,1)};
 \addplot[figguide,forget plot] coordinates {(0.2109375,0)(0.2109375,1)};
 \addplot[figsolid,domain=0:0.09375] {1};\addlegendentry{Total comparison $x^{\mathrm U}$}
 \addplot[figsolid,domain=0.09375:0.2109375,forget plot] {figshare(x)};
 \addplot[figsolid,domain=0.2109375:0.275,forget plot] {0.2};
 \addplot[figdash,domain=0:0.2109375] {figpersonal(x)};\addlegendentry{Personal search $x_P^{\mathrm U}$}
 \addplot[figdash,domain=0.2109375:0.275,forget plot] {0.2};
 \addplot[figdot,domain=0:0.09375] {1-figpersonal(x)};\addlegendentry{Agent adoption $a^{\mathrm U}$}
 \addplot[figdot,domain=0.09375:0.2109375,forget plot] {figshare(x)-figpersonal(x)};
 \addplot[figdot,domain=0.2109375:0.275,forget plot] {0};
\end{axis}
\end{tikzpicture}
\caption{Search and adoption conditional on access (linear demand, $\bar v=1$, $k$ uniform on $[0,135/128]$, so $b=x^{\mathrm B}=1/5$). In the shaded intermediate regime, $B(x^{\mathrm U})=k_A$ determines total comparison, and $H(k_A)$ determines personal search. To the left everyone compares; to the right there is no adoption. The difference between one and total comparison is the share following sponsorship.}
\label{fig:adoption}
\end{figure}
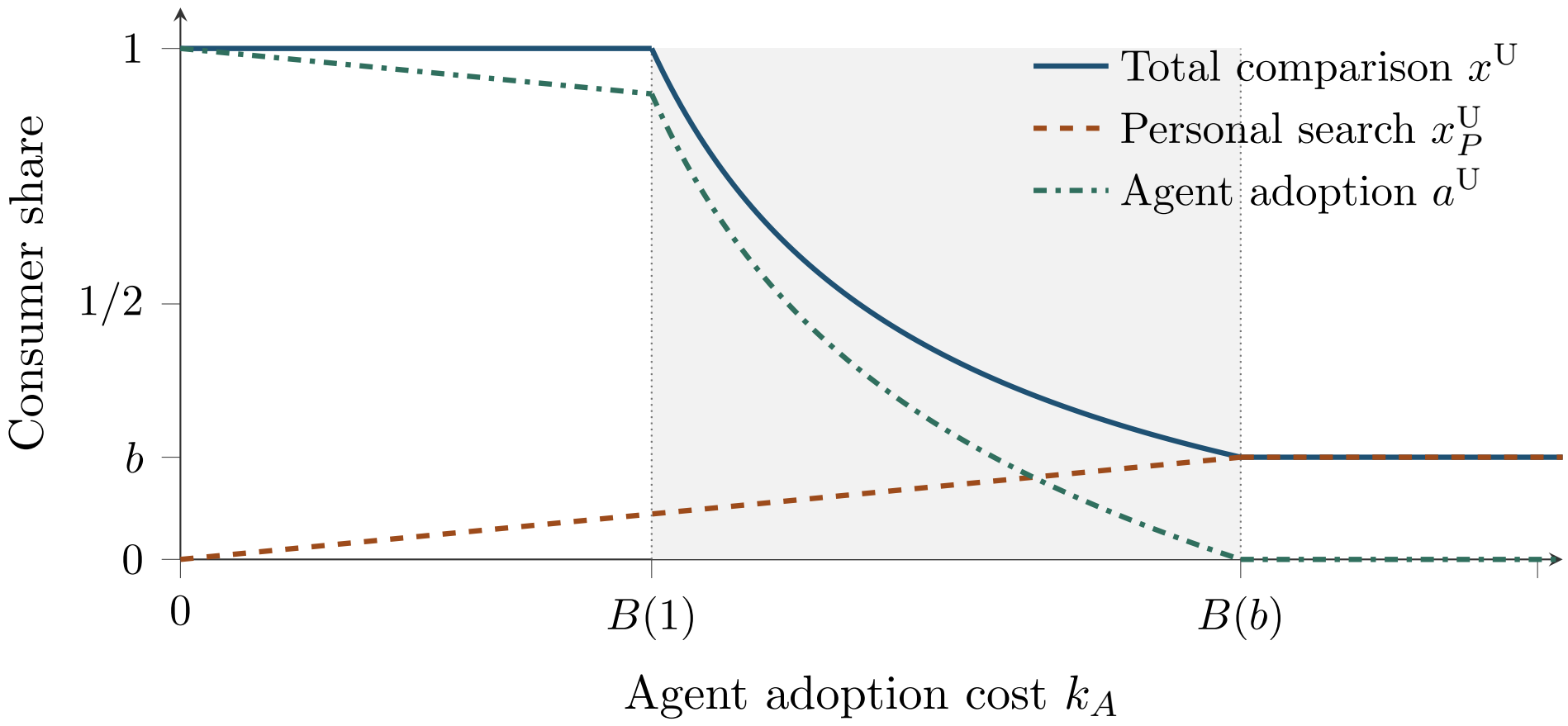

For the power-demand family in \eqref{eq:power}, the private comparison gain takes the explicit form
\begin{equation}
\Delta(t)=\frac{1-\rho}{r+1}(\bar v-t)^{r+1}.
\label{eq:deltapower}
\end{equation}
This expression, together with the fee policy in \eqref{eq:Tpower}, generates the three adoption regions illustrated in Figure~\ref{fig:adoption} for linear demand.

Figure~\ref{fig:adoption} separates total comparison, personal search, and agent adoption as the cost of delegation declines. In the intermediate region, total comparison is pinned down by the common agent cost through $B(x^{\mathrm U})=k_A$, while the distribution of personal search costs determines how many of those comparison shoppers use an agent rather than search themselves. Two markets can consequently have the same comparison share and commission but different adoption rates and search expenditures.

The boundary at universal comparison is particularly important for welfare. During partial diffusion, cheaper agents induce higher commissions and product prices. After all consumers compare, that price response ceases, and further technological progress saves real shopping resources. Section~\ref{sec:welfare} evaluates the consequences of these two regimes for consumers and total surplus.
\subsection{Marketplace access and exclusion}
\label{sec:access}

We now consider the marketplace's initial access decision. Its control is whether to permit or exclude independent shopping agents; it anticipates consumers' shopping decisions and its own optimal commission under either choice. Because exclusion is costless, its objective is simply to choose the regime yielding the greater sum of advertising receipts and transaction commissions. The economic issue is whether commissions on agent-induced comparison purchases compensate for the sponsorship revenue those purchases displace.

Write $b=x^{\mathrm B}$ for the comparison share without agents, characterized by \eqref{eq:baseline}, and recall the private comparison benefit $B(x)$ from \eqref{eq:B}. The comparison share under access, $x^{\mathrm U}$, is characterized in Proposition~\ref{prop:search}. Let 
\[
R^*(x)=R(T(x),x)
\]
denote optimized marketplace profit. The following lemma show that the optimized market profit is convex, admitting a unique minimum. 
\begin{lemma}[Convexity of optimized marketplace profit]
\label{lem:convexity}
The function $R^*$ is strictly convex on $[0,1]$. It satisfies
\[
R^*(0)=R^*(1)=M,\qquad R^*(x)<M\quad(0<x<1).
\]
The minimizing share $x_R=\arg\min_x R^*(x)$ is unique and belongs to $(0,1)$. Marketplace profit strictly decreases on $[0,x_R]$ and strictly increases on $[x_R,1]$.
\end{lemma}
The marketplace chooses between $R^*(x^{\mathrm U})$ under access and $R^*(b)$ under exclusion. The marketplace's profit advantage from excluding agents is given by
\begin{equation}
L(b,x^{\mathrm U})=R^*(b)-R^*(x^{\mathrm U}).
\label{eq:block}
\end{equation}
The marketplace excludes agents if this difference is positive and permits them if it is negative. The question is therefore how profitable an additional comparison shopper is, given the commission the marketplace will choose.

\paragraph{The value of a comparison shopper.}

When a consumer switches from sponsorship to price comparison, the marketplace loses the revenue associated with steering that consumer but earns commission revenue on the comparison purchase. By the envelope theorem, the effect on optimized profit is
\begin{equation}
R^{*\prime}(x)=R_{\mathrm C}(T(x))-R_{\mathrm S}(T(x)).
\label{eq:env}
\end{equation}
An additional comparison shopper generates $R_{\mathrm C}(T(x))$ in marketplace revenue and replaces a shopper worth $R_{\mathrm S}(T(x))$ under sponsorship. When comparison is uncommon, the marketplace maintains a low commission to preserve sponsored profits, so the revenue lost from sponsorship exceeds the revenue gained from comparison. As more consumers compare, the marketplace raises its commission. Revenue per comparison shopper rises, while revenue per sponsored shopper falls. Eventually the ranking reverses: the marketplace earns more from an additional comparison shopper than from the sponsored shopper that consumer replaces.

The two revenue sources are equally profitable at $x_R$. The marketplace earns monopoly profit through the sponsorship auction when nobody compares and through commissions when everyone compares. With both populations present, the common commission cannot maximize revenue from each. The marketplace therefore finds the transition between these sources of revenue less profitable than either endpoint.

\paragraph{The access decision.}

The marketplace's initial shopping population determines where agents move it along this profit curve. If $b\geq x_R$, additional comparison raises profit and the marketplace has no strict incentive to exclude agents. If $b<x_R$, agents initially reduce profit, but sufficiently extensive comparison restores it. Denote by $\widehat x_R(b)\in(x_R,1]$ the comparison share at which profit again equals its baseline level:
\begin{equation}
R^*(\widehat x_R(b))=R^*(b),
\label{eq:recoverR}
\end{equation}
where $\widehat x_R(0)=1$. Agents that induce comparison beyond this point are profitable for the marketplace to accommodate. Between $b$ and the recovery threshold, lost sponsorship revenue exceeds the additional commission revenue, so exclusion is preferred. Proposition~\ref{prop:search} maps this interval of comparison shares into an interval of adoption costs.

\begin{proposition}[Marketplace exclusion]
\label{prop:block}
The marketplace strictly prefers to exclude shopping agents if and only if the initial comparison share is below its profit-minimizing level, $b<x_R$, and the agent cost lies in the intermediate range
\begin{equation}
B(\widehat x_R(b))<k_A<B(b).
\label{eq:costblock}
\end{equation}
In all other cases, allowing agents is weakly optimal. The marketplace is indifferent precisely when access leaves comparison unchanged, $x^{\mathrm U}=b$, or restores its baseline profit, $x^{\mathrm U}=\widehat x_R(b)$ for $b<x_R$. Otherwise, it strictly prefers access.
\end{proposition}

The marketplace's incentive to resist agents is concentrated on technologies that move it partway from advertising-based to commission-based monetization. Expensive agents leave most sponsored demand intact. More effective agents can undermine advertising revenue while a substantial sponsored population still limits how much the marketplace can earn through commissions. Once agents become sufficiently effective, the marketplace can recover its revenue through commissions and prefers to accommodate them. With universal comparison, sponsorship has no value and the marketplace again earns $M$.

\begin{figure}[t]
\centering
\begin{tikzpicture}
\begin{axis}[marketaxis,width=0.81\textwidth,height=6.1cm,
 xlabel={Potential comparison share $x^{\mathrm U}$},ylabel={Marketplace profit},
 xmin=0,xmax=1.02,ymin=0.218,ymax=0.253,
 xtick={0,0.2,0.33333333,0.5,1},
 xticklabels={$0$,$b$,$x_R$,$\widehat{x}_R(b)$,$1$},
 ytick={0.22,0.23,0.24,0.25},
 yticklabels={$0.22$,$0.23$,$0.24$,$M$},
 legend style={at={(0.59,0.98)},anchor=north}]
 \fill[figorange!12] (axis cs:0.2,0.2181) rectangle (axis cs:0.5,0.225);
 \addplot[figsolid,domain=0:1] {figprofit(x)};
 \addlegendentry{$R^*(x^{\mathrm U})$}
 \addplot[figdash] coordinates {(0.2,0.225)(1,0.225)};
 \addlegendentry{$R^*(b)$}
 \addplot[figguide,forget plot] coordinates {(0.2,0.218)(0.2,0.225)(0.5,0.225)(0.5,0.218)};
 \addplot[figguide,forget plot] coordinates {(0.33333333,0.218)(0.33333333,0.22222222)};
 \addplot[only marks,mark=*,mark size=1.8pt,black,forget plot] coordinates {(0.2,0.225)(0.5,0.225)(0.33333333,0.22222222)};
 \node[font=\footnotesize,anchor=center] at (axis cs:0.35,0.220) {Exclude};
\end{axis}
\end{tikzpicture}
\caption{Marketplace access incentives under linear demand ($b=1/5$). The marketplace excludes agents when the profit from the comparison population they would induce is below the baseline profit $R^*(b)$. The shaded interval is $b<x^{\mathrm U}<\widehat x_R(b)$; the marketplace is indifferent at its endpoints.}
\label{fig:exclusion}
\end{figure}
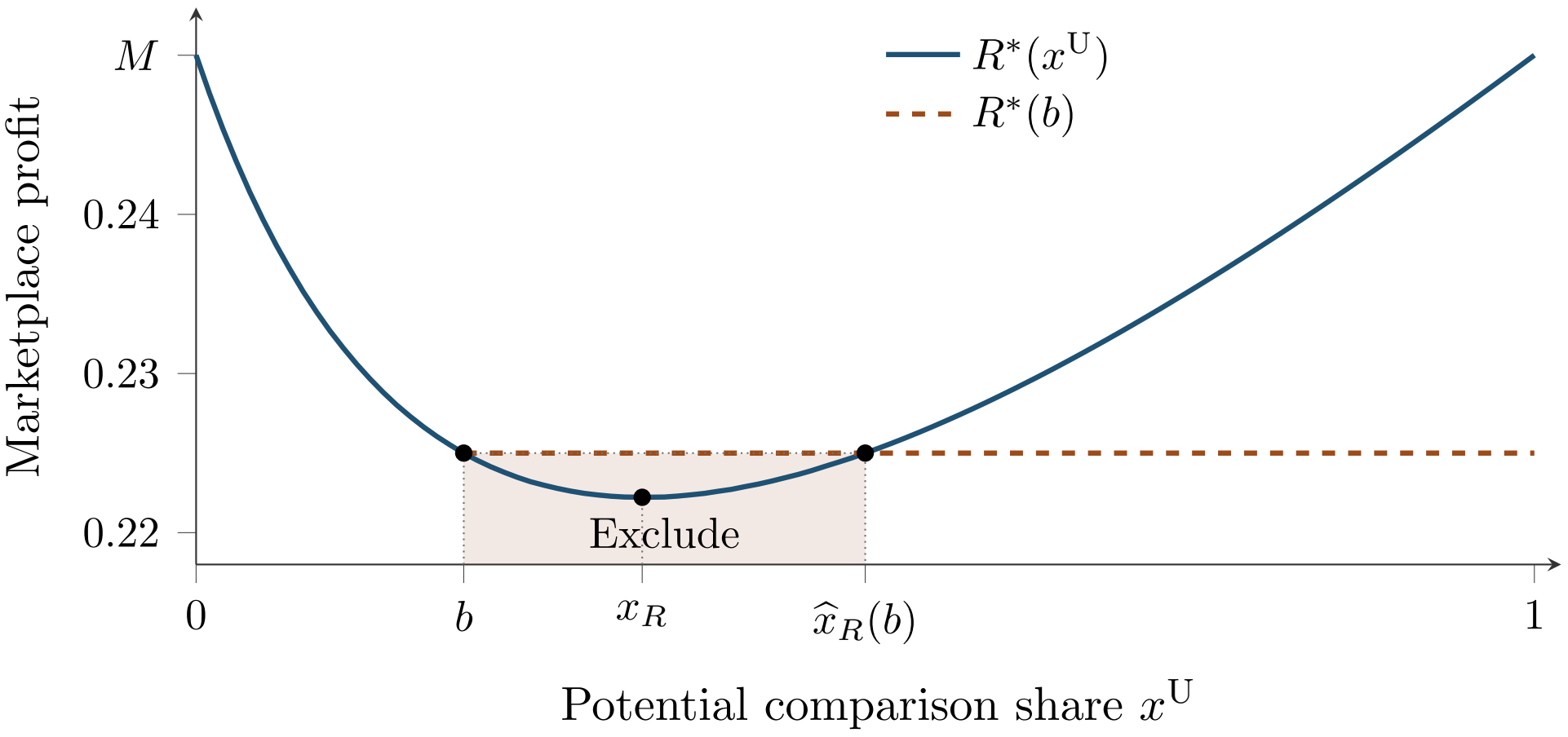

Figure~\ref{fig:exclusion} illustrates how the initial search population shapes the access decision. Where personal search is uncommon, the marketplace earns substantial revenue from sponsorship and has more to lose when agents attract consumers away from sponsored listings. Where comparison is already common, the marketplace has adjusted its commission toward monetizing those purchases. Indeed, the recovery threshold $\widehat x_R(b)$ decreases with $b$ below $x_R$: less additional comparison is needed before access becomes profitable. The comparison is between the shopping population under access and the one preserved under exclusion; if agents are excluded, the realized comparison share remains $b$.

The magnitude of the lost revenue is modest under linear demand. In that case,
\[
R^*(x)=\frac{\bar v^2(1+x)^2}{4(1+3x)},
\qquad
x_R=\frac13,
\qquad
R^*(x_R)=\frac89 M.
\]
Starting from no comparison, the largest decline in marketplace profit is therefore $M/9$. More generally, for $0\leq b<1/3$ the recovery share is $\widehat x_R(b)=(1-b)/(1+3b)$, so a marketplace starting with $b=1/5$ recovers its baseline profit when half of consumers compare. This illustrates why a marketplace can resist the introduction of a moderately effective agent yet favor the availability of a more effective one.

\section{Welfare}
\label{sec:welfare}

The availability of shopping agents changes both how consumers compare offers and the prices they face. We first evaluate consumer welfare conditional on access, including the resources spent on comparison. We then ask whether the marketplace's access decision maximizes total welfare.

\subsection{Consumer welfare}
\label{sec:netwelfare}

We now evaluate agent access from the consumers' perspective. Each consumer chooses between following sponsorship, searching personally and, when permitted, using an agent, taking equilibrium prices and the costs of the available shopping methods as given. We compare the resulting net utility with the utility that the same consumer would obtain without agents, allowing the marketplace's commission to adjust in each regime. The central question is whether the resources saved through delegation outweigh the price changes induced by adoption. At surcharge $t$, a consumer with personal search cost $k$ obtains the following maximized utilities without agents and with access:
\begin{align}
 U_B(k,t)&=\max\{S(p_{\mathrm S}(t)),S(c+t)-k\},\label{eq:UB}\\
 U_A(k,t)&=\max\{S(p_{\mathrm S}(t)),S(c+t)-k,S(c+t)-k_A\}.
 \label{eq:UA}
\end{align}
Write $N_B(t)=\int U_B(k,t)\,\dd H(k)$ and $N_A(t;k_A)=\int U_A(k,t)\,\dd H(k)$. Aggregate net consumer surplus in the two regimes is $N^{\mathrm B}=N_B(t^{\mathrm B})$ and $N^{\mathrm U}=N_A(t^{\mathrm U};k_A)$. These payoffs already deduct personal search and agent adoption costs. Gross consumer surplus, which excludes those costs, is
\begin{equation}
 \CS(t,x)=(1-x)S(p_{\mathrm S}(t))+xS(c+t).
 \label{eq:C}
\end{equation}
Since sellers earn zero net profit, total welfare in either regime equals net consumer surplus plus marketplace profit: $W^{\mathrm B}=N^{\mathrm B}+R^*(b)$ and $W^{\mathrm U}=N^{\mathrm U}+R^*(x^{\mathrm U})$, where $b=x^{\mathrm B}$.

\paragraph{Partial diffusion.}
Suppose agents raise comparison above its baseline level but some consumers still follow sponsored placement, so $b<x^{\mathrm U}<1$. In equilibrium, consumers who are indifferent between using an agent and following sponsorship obtain the same net surplus from either method:
\begin{equation}
 S(c+t^{\mathrm U})-k_A=S(p_{\mathrm S}(t^{\mathrm U})).
 \label{eq:indifference}
\end{equation}
Consequently, the additional shopping option gives no consumer more utility at the new commission than the two original options:
\begin{equation}
 U_A(k,t^{\mathrm U})=U_B(k,t^{\mathrm U})<U_B(k,t^{\mathrm B})
 \qquad\text{for every }k.
 \label{eq:partialutility}
\end{equation}
The strict inequality follows because additional comparison raises the commission, increasing both the sponsored and the competitive prices. Every consumer therefore loses from access, including consumers who adopt agents and save on personal search. The same conclusion holds at the boundary $k_A=B(1)$ for $b<1$: all consumers compare, but the agent option is still exactly as valuable as following sponsorship at the new commission.

The mechanism is a pecuniary adoption externality. At a fixed commission, an agent expands a consumer's shopping options and cannot lower their utility. As adoption spreads, however, the marketplace raises its commission until the advantage of using an agent is absorbed by its cost. Consumers make optimal shopping decisions given the prevailing commission but do not account for how collective adoption changes that commission. Within the partial-diffusion regime, making agents cheaper induces a further fee increase and strictly reduces net consumer surplus. The adoption rate, or the lower purchase prices paid by adopters relative to non-adopters, therefore need not reveal the welfare effect of the technology.

\paragraph{Full comparison.}
When every consumer compares prices, the marketplace chooses the surcharge $m$, yielding the common purchase price $p^m$. Further reductions in agent costs no longer change commissions or product prices. Consumers simply use the cheaper means of comparison, so their utility is
\begin{equation}
 U_A(k,m)=S(p^m)-\min\{k,k_A\}.
 \label{eq:fullutility}
\end{equation}
For an incomplete baseline $b<1$, define the aggregate resources spent on comparison at full diffusion by
\begin{equation}
 C_A(k_A)=\int\min\{k,k_A\}\,\dd H(k)=\int_0^{k_A}[1-H(v)]\,\dd v.
 \label{eq:fullcost}
\end{equation}
Thus $N^{\mathrm U}=S(p^m)-C_A(k_A)$ and $W^{\mathrm U}=S(p^m)+M-C_A(k_A)$. Define the potential gains at zero agent cost by
\begin{equation}
 d_N=S(p^m)-N^{\mathrm B},\qquad
 d_W=S(p^m)+M-W^{\mathrm B}=d_N+M-R^*(b).
 \label{eq:recoverygaps}
\end{equation}
Relative to the baseline, net consumer surplus changes by $d_N-C_A(k_A)$ and total welfare by $d_W-C_A(k_A)$. Both rise as agents become cheaper once comparison is universal. Whether either ultimately exceeds its baseline level depends on the corresponding potential gain $d_N$ or $d_W$. In particular, recovery is not guaranteed by general demand assumptions; when $d_N>0$, sufficiently inexpensive agents restore aggregate consumer welfare. Since $d_W\geq d_N$, recovery of aggregate consumer welfare also implies recovery of total welfare. Where the recovery points occur at interior adoption costs, denote them by $k_N$ and $k_W$, satisfying $C_A(k_N)=d_N$ and $C_A(k_W)=d_W$. The full threshold classification is established in the proof of Proposition~\ref{prop:adoption} in the appendix.

Individual consumers need not recover together. Those who previously searched at low personal cost may lose from the higher product price even when agent use is free. Others, particularly those who previously followed sponsorship or incurred substantial personal search costs, can gain once delegation becomes sufficiently inexpensive. If instead $b=1$, all consumers already compare and the commission remains at $m$; agents then generate only resource savings. If agents induce no additional comparison and $b<1$, access leaves welfare unchanged.

\begin{proposition}[Consumer surplus]
\label{prop:adoption} The equilibrium has the following implications for consumer surplus. 
\begin{enumerate}[label=$(\roman*)$]
 \item If $b<x^{\mathrm U}<1$, or if $b<1$ and $k_A=B(1)$, every consumer strictly loses from agent access. Within partial diffusion, net consumer surplus falls strictly as agents become cheaper.
 \item If $b<1$ and comparison is universal, consumer and total welfare changes are, respectively, $d_N-C_A(k_A)$ and $d_W-C_A(k_A)$. Both increase as $k_A$ falls, but recovery relative to the baseline depends on the signs and magnitudes of $d_N$ and $d_W$.
\end{enumerate}
\end{proposition}

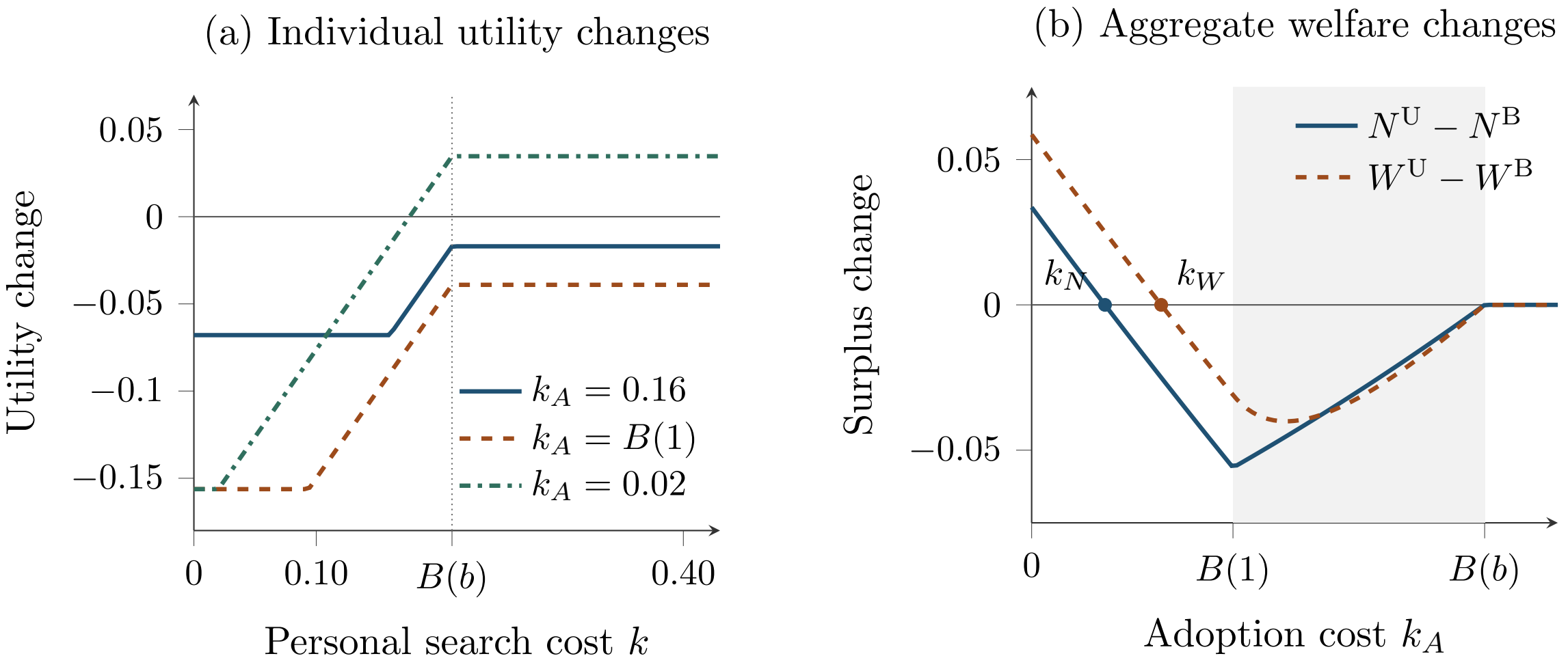
\begin{figure}[t]
\centering
\begin{minipage}[t]{0.48\textwidth}
\centering
\begin{tikzpicture}
\begin{axis}[marketaxis,width=0.89\linewidth,height=5.8cm,
 title={(a) Individual utility changes},xlabel={Personal search cost $k$},
 ylabel={Utility change},xmin=0,xmax=0.43,ymin=-0.18,ymax=0.07,
 xtick={0,0.1,0.2109375,0.4},xticklabels={$0$,$0.10$,$B(b)$,$0.40$},
 ytick={-0.15,-0.1,-0.05,0,0.05},
 legend style={at={(0.98,0.04)},anchor=south east}]
 \addplot[black!65,thin,forget plot] coordinates {(0,0)(0.43,0)};
 \addplot[figsolid,domain=0:0.43] {figaccessU(x,0.16,figfee(figshare(0.16)))-figbaseU(x,0.25)};\addlegendentry{$k_A=0.16$}
 \addplot[figdash,domain=0:0.43] {figaccessU(x,0.09375,0.5)-figbaseU(x,0.25)};\addlegendentry{$k_A=B(1)$}
 \addplot[figdot,domain=0:0.43] {figaccessU(x,0.02,0.5)-figbaseU(x,0.25)};\addlegendentry{$k_A=0.02$}
 \addplot[figguide,forget plot] coordinates {(0.2109375,-0.18)(0.2109375,0.07)};
\end{axis}
\end{tikzpicture}
\end{minipage}\hfill
\begin{minipage}[t]{0.48\textwidth}
\centering
\begin{tikzpicture}
\begin{axis}[marketaxis,width=0.89\linewidth,height=5.8cm,
 title={(b) Aggregate welfare changes},xlabel={Adoption cost $k_A$},
 ylabel={Surplus change},xmin=0,xmax=0.245,ymin=-0.075,ymax=0.075,
 xtick={0,0.09375,0.2109375},xticklabels={$0$,$B(1)$,$B(b)$},
 ytick={-0.05,0,0.05},
 legend style={at={(0.98,0.98)},anchor=north east}]
 \fill[black!5] (axis cs:0.09375,-0.075) rectangle (axis cs:0.2109375,0.075);
 \addplot[black!65,thin,forget plot] coordinates {(0,0)(0.245,0)};
 \addplot[figsolid,domain=0:0.245] {figgainN(x)};\addlegendentry{$N^{\mathrm U}-N^{\mathrm B}$}
 \addplot[figdash,domain=0:0.245] {figgainN(x)+figprofit(figshare(x))-9/40};\addlegendentry{$W^{\mathrm U}-W^{\mathrm B}$}
 \addplot[only marks,mark=*,mark size=1.7pt,figblue,forget plot] coordinates {(0.03414651,0)};
 \addplot[only marks,mark=*,mark size=1.7pt,figorange,forget plot] coordinates {(0.06031859,0)};
 \node[font=\footnotesize,anchor=south east] at (axis cs:0.03414651,0) {$k_N$};
 \node[font=\footnotesize,anchor=south west] at (axis cs:0.06031859,0) {$k_W$};
\end{axis}
\end{tikzpicture}
\end{minipage}
\caption{Net welfare effects conditional on access, relative to the pre-agent market (same example as Figure~\ref{fig:adoption}). Panel (a) compares welfare by personal search cost at two costs inducing full comparison and one inducing partial comparison; the vertical line marks the original search cutoff. Panel (b) shows distinct recovery costs for aggregate net consumer surplus and total welfare, $k_N$ and $k_W$. Shopping costs are included in both welfare measures.}
\label{fig:netwelfare}
\end{figure}

Figure~\ref{fig:netwelfare} illustrates the distinction between partial and full diffusion. In panel (a), every consumer loses while comparison is partial, whereas sufficiently cheap agents at full comparison benefit high-cost consumers even though some low-cost searchers still lose. In panel (b), net consumer surplus and total welfare begin to recover only after adoption is sufficiently inexpensive; in the illustrated example, total welfare recovers first because marketplace profit has already returned to its monopoly level. Technological improvements therefore have different effects during the transition toward universal comparison and after that transition is complete.

\FloatBarrier
\subsection{Total welfare and efficiency of access}
\label{sec:efficiency}

We now consider the marketplace's access decision from the perspective of total welfare. The marketplace chooses whether to permit agents to maximize its revenue from commissions and sponsorship, anticipating the equilibrium under each decision. A social evaluator takes those equilibria as given and chooses the regime with the higher sum of marketplace profit and consumers' net surplus. The question is whether the marketplace's private access incentive implements this social objective.

Let $G=R^*(x^{\mathrm U})-R^*(b)$ denote the marketplace's gain from access and $\Delta N=N^{\mathrm U}-N^{\mathrm B}$ the change in net consumer surplus. Because exclusion has no resource cost and sellers earn zero net profit, private and social gains from allowing agents satisfy
\begin{equation}
 \Delta\Pi=G,\qquad \Delta W=G+\Delta N.
 \label{eq:accessW}
\end{equation}
The marketplace internalizes the change in its own revenue but not the effect of its commission adjustment on consumers.

The welfare results place a strong restriction on profitable exclusion. Under unrestricted commissions, the marketplace can strictly prefer blocking agents only when they move comparison partway from sponsorship toward universal comparison. In precisely this regime, every consumer loses from access. Thus a marketplace that strictly prefers exclusion also preserves the socially preferred outcome. This alignment does not extend to voluntary access: commission revenue may recover sufficiently to make agents profitable for the marketplace even while consumers remain worse off by more than the marketplace gains.

\begin{proposition}[Efficiency of marketplace access]
\label{prop:effaccess}
Under unrestricted commissions, whenever the marketplace strictly prefers to exclude shopping agents, exclusion also yields strictly higher total welfare:
\[
 R^*(b)>R^*(x^{\mathrm U})\quad\Longrightarrow\quad W^{\mathrm B}>W^{\mathrm U}.
\]
Conversely, the marketplace may strictly prefer access even when $W^{\mathrm U}<W^{\mathrm B}$. At private indifference, exclusion can also prevent socially valuable savings in comparison costs.
\end{proposition}

The possibility of inefficient access follows directly from the marketplace's profit-recovery threshold. Consider an initial comparison share $0<b<x_R$. At $x^{\mathrm U}=\widehat x_R(b)$, access restores the marketplace's baseline profit, so $G=0$, but diffusion is still partial and consumers strictly lose. For comparison shares slightly above this threshold, the marketplace strictly gains from admitting agents while the loss to consumers still exceeds that gain. Such shares are supported by an interval of agent costs. Consequently, socially inefficient accommodation is a robust possibility, even without restrictions on the marketplace's commission.

Private indifference can produce the opposite discrepancy. When the baseline already has universal personal search, access to agents does not change the shopping population or the marketplace's commission. It can nevertheless reduce the resources consumed by search. The marketplace is indifferent, while society strictly prefers access whenever consumers make positive savings. At the other extreme, if agents are so expensive that nobody changes shopping behavior, both the marketplace and consumers are indifferent.

The access decision therefore provides asymmetric information about welfare. Strictly profitable exclusion under unrestricted commissions is socially efficient; profitable accommodation need not be. This benchmark is relevant for regulation, which limits the marketplace's ability to replace lost sponsorship revenue with commissions and can consequently change its willingness to admit agents.

\section{Regulation}
\label{sec:policy}

We now solve the regulator's problem. The regulator can cap the marketplace's common transaction commission and require it to admit independent shopping agents. The marketplace subsequently chooses its permissible commission and, unless access is mandatory, whether to exclude agents; consumers and sellers respond as in the preceding sections. The regulator maximizes total welfare, including real shopping costs. Its problem is to choose a cap and an access rule, anticipating how both instruments affect prices, comparison, and the marketplace's incentive to admit agents.

Commission caps have precedents in platform markets, including restrictions on certain fees charged to restaurants by third-party food-delivery services in New York City \citep{nycfees}; related steering restrictions are studied by \citet{tehwright2022}. In our model the cap applies to the common transaction commission, while the sponsored-placement auction remains available.

\paragraph{The marketplace's response to a cap.}
Let $\tau\in[0,m]$ denote the effective cap on the transaction surcharge, corresponding to an ad valorem commission cap $\bar f$ through $\tau=\min\{c\bar f/(1-\bar f),m\}$ for $\bar f<1$, and $\tau=m$ for $\bar f=1$. Taking the comparison share $x$ as given, the marketplace maximizes advertising and commission revenue subject to this constraint. Its optimal surcharge is
\begin{equation}
T_\tau(x)=\min\{T(x),\tau\}.
\label{eq:cap}
\end{equation}
The cap also affects the comparison share that consumers choose. Let $t^{\mathrm B}$ and $t^{\mathrm U}$ denote the previously derived equilibrium surcharges without and with agents under unrestricted commissions. When access is excluded or required, respectively, the regulated continuation surcharges are
\begin{align}
t_B^{\mathrm{cap}}&=\min\{t^{\mathrm B},\tau\},\qquad x_B^{\mathrm{cap}}=H(\Delta(t_B^{\mathrm{cap}})),\label{eq:capB}\\
t_A^{\mathrm{cap}}&=\min\{t^{\mathrm U},\tau\}.\label{eq:capadoption}
\end{align}
These surcharges are unique. At a cap that leaves consumers indifferent between delegation and sponsorship, several comparison shares may be consistent with equilibrium; the distinction matters for marketplace revenue but will not change the optimal-policy characterization. The proof of Proposition~\ref{prop:policy} gives the full correspondence.

\paragraph{The welfare trade-off.}
A commission affects welfare through both the quantity purchased and the resources used to find the cheapest offer. Define gross total surplus from a transaction at price $p$ by $V(p)=S(p)+(p-c)D(p)$. Since $V'(p)=(p-c)D'(p)<0$ above marginal cost, a higher transaction price destroys surplus. At a given surcharge $t$, replacing a sponsored purchase at $p_{\mathrm S}(t)$ by a comparison purchase at $c+t$ creates the gross efficiency gain
\begin{equation}
E(t)=V(c+t)-V(p_{\mathrm S}(t))=\Delta(t)+R_{\mathrm C}(t)-R_{\mathrm S}(t)>0.
\label{eq:fixedfeeW}
\end{equation}
A consumer nevertheless compares when the private price benefit $\Delta(t)$ exceeds the personal search cost, rather than when the gross efficiency gain $E(t)$ exceeds it. In particular, at a zero commission, $E(0)=\Delta(0)-M<\Delta(0)$: some privately worthwhile search can use more resources than the additional consumption is worth. Raising the commission can discourage such search, but it also raises the prices paid by shoppers who continue to purchase.

\paragraph{The best policy without agents.}
First suppose the marketplace excludes agents. At surcharge $t$, the share of consumers who compare personally is $H(\Delta(t))$; they pay the lower product price but incur their individual search costs. Total welfare is therefore
\begin{equation}
\mathcal W_B(t)=V(p_{\mathrm S}(t))+H(\Delta(t))E(t)-\int_0^{\Delta(t)}k\,\dd H(k).
\label{eq:regulatedWb}
\end{equation}
A binding cap can implement any conventional-market surcharge $t\in[0,t^{\mathrm B}]$. The best welfare obtainable without agents is consequently
\begin{equation}
W_B^{\mathrm{opt}}=\max_{0\leq t\leq t^{\mathrm B}}\mathcal W_B(t),\qquad t_B^{\mathrm{opt}}\in\arg\max_{0\leq t\leq t^{\mathrm B}}\mathcal W_B(t).
\label{eq:bestBreg}
\end{equation}
The maximizing cap need not be zero. If $H$ has density $h$, the welfare effect of raising a binding surcharge, with $x=H(\Delta(t))$, is
\begin{equation}
\mathcal W_B'(t)=(1-x)V'(p_{\mathrm S})p_{\mathrm S}'(t)+x\,tD'(c+t)+h(\Delta(t))\Delta'(t)\,[E(t)-\Delta(t)].
\label{eq:regulatedFOC}
\end{equation}
The first two terms are losses from higher prices. The final term is positive only when the fee reduces socially excessive personal search, that is, when comparison shoppers generate less marketplace revenue than sponsored shoppers, $R_{\mathrm C}(t)<R_{\mathrm S}(t)$. Thus an optimal conventional cap is below the surcharge at which those two revenue sources become equally profitable. This also gives the marketplace a reason to exclude agents that would expand comparison at the optimal conventional cap.

\paragraph{The best policy with agents.}
Now consider mandatory access. If everyone compares, consumers use whichever method has the lower real resource cost, $\min\{k,k_A\}$. The regulator maximizes welfare in this regime by setting the commission to zero: comparison purchases then occur at marginal cost, and a higher fee saves no comparison resources. Universal comparison consequently yields
\begin{equation}
W_A^0(k_A)=S(c)-C_A(k_A),\qquad C_A(k_A)=\int_0^\infty\min\{k,k_A\}\,\dd H(k).
\label{eq:bestAreg}
\end{equation}
At a zero cap this outcome is an equilibrium whenever the agent cost is below the private gain from comparison, $k_A<\Delta(0)$. If agents are too expensive to induce universal comparison, the expression in \eqref{eq:bestAreg} cannot exceed the best conventional-market welfare.

The important point is that a policy inducing only partial agent adoption cannot improve on both alternatives. Partial adoption requires consumers to be indifferent between an agent and sponsorship, $k_A=\Delta(t)$. Let $\mathcal W_A(t,x)$ denote total welfare under access at surcharge $t$ and comparison share $x$. The social gain from additional adoption relative to personal search alone is
\begin{equation}
\mathcal W_A(t,x)-\mathcal W_B(t)=[x-H(k_A)]\,[E(t)-k_A]=[x-H(k_A)]\,[R_{\mathrm C}(t)-R_{\mathrm S}(t)].
\label{eq:partialRegW}
\end{equation}
When the bracketed gain is nonnegative, universal comparison at the same fee is at least as valuable, and eliminating the commission raises welfare further. When it is negative, the extra comparison is socially wasteful. The conventional-market policy then dominates if that fee is attainable without agents; otherwise the fee and comparison response under partial adoption reduce both consumer welfare and marketplace revenue relative to the unrestricted conventional equilibrium. The proof of Proposition~\ref{prop:policy} covers the possible indifference equilibria.

The regulator's problem therefore reduces to comparing the welfare attainable from universal comparison at a zero commission with the maximum welfare attainable without agents.

For the parametric characterization, suppose demand is given by \eqref{eq:power} and personal search costs follow the constant-elasticity distribution $H(k)=\min\{(k/\kappa)^\nu,1\}$ for $k\geq0$, where $\nu>0$ and $\kappa>\Delta(0)$.

\begin{proposition}[Optimal regulation]
\label{prop:policy}
Under power demand and constant-elasticity attention, there exists a unique welfare-maximizing surcharge $t^*$ under conventional shopping, solving
\[
t^*=\arg\max_{0\leq t\leq t^{\mathrm B}}\mathcal W_B(t),
\]
and a unique critical agent cost $k_A^*$ satisfying
\[
\int_0^\infty\min\{k,k_A^*\}\,\dd H(k)
=S(c)-\mathcal W_B(t^*).
\]
The optimal regulatory policy is characterized as follows:
\begin{enumerate}
\item[(i)] If $k_A<k_A^*$, the regulator imposes a zero commission cap and mandates agent access. All consumers compare prices using the cheaper of personal search and the agent.

\item[(ii)] If $k_A>k_A^*$, the regulator implements the conventional-shopping surcharge $t^*$ without mandating agent access. The marketplace excludes agents whenever their admission would expand comparison.

\item[(iii)] If $k_A=k_A^*$, both policies maximize total welfare.
\end{enumerate}
No policy inducing partial agent diffusion achieves strictly higher total welfare.
\end{proposition}

The proposition establishes a threshold structure for optimal regulation. When agents are sufficiently inexpensive, universal comparison generates enough surplus to justify the resources spent on search. The regulator then eliminates commissions, allowing consumers to purchase at marginal cost, and requires the marketplace to admit agents. As the cost of delegation $k_A$ increases, the resources required for universal comparison, $C_A(k_A)$, rise, while the welfare attainable under conventional shopping remains unchanged. At the critical cost $k_A^*$, the regulator switches to conventional shopping. The optimal policy therefore changes discretely between two arrangements rather than inducing a gradual reduction in agent adoption.

The optimal commission under conventional shopping reflects a separate trade-off. Consumers decide whether to search based on the private benefit $\Delta(t)$, although the social efficiency gain is only $E(t)$. Their difference, $\Delta(t)-E(t)=R_{\mathrm S}(t)-R_{\mathrm C}(t)$, measures the incentive for socially excessive comparison. A positive commission can reduce this excess by discouraging personal search, at the cost of higher product prices and lower consumption. The optimal surcharge $t^*$ balances these effects. In particular, it lies below the surcharge at which comparison and sponsored shoppers generate equal marketplace revenue, since beyond that point discouraging further comparison no longer provides a social benefit. When the optimal conventional surcharge is positive, the transition at $k_A^*$ also entails a discrete change in the regulated commission.

The access requirement is essential to implementing the optimal policy when inexpensive agents displace sponsored shopping. At a zero commission, the marketplace cannot earn revenue from comparison transactions. If some consumers would otherwise follow sponsorship, admitting agents that induce universal comparison reduces marketplace profit by $M[1-H(\Delta(0))]>0$. The marketplace would therefore exclude agents even when universal comparison maximizes total welfare. The regulator must combine the zero commission cap with mandatory access to implement that outcome. When conventional shopping is optimal, the marketplace's incentive to preserve sponsorship instead supports the regulator's preferred arrangement, and an access requirement is unnecessary.

The optimal policy thus addresses two distinct inefficiencies: commissions distort transaction prices, while privately optimal comparison can consume excessive search resources. The relative importance of these inefficiencies determines both the commission cap and the appropriate access regime.

\clearpage
\section{Conclusion}

Independent shopping agents alter marketplace incentives even when purchases continue to take place on the marketplace. By directing consumers away from sponsored placements and toward price comparison, agents shift the basis of marketplace revenue from advertising to transaction commissions. The marketplace responds to a growing comparison population by raising its common commission, increasing the prices paid by both comparison shoppers and those who follow sponsorship. When agents induce additional but incomplete comparison, this response leaves every consumer worse off. Once comparison becomes universal, further reductions in the cost of delegation generate shopping-resource savings without additional price increases.

The change in revenue sources also determines the marketplace's incentive to permit agents. The transition initially reduces profit as sponsored demand declines, while sufficiently extensive comparison permits the marketplace to recover revenue through commissions. The marketplace may consequently exclude agents of intermediate effectiveness and accommodate more effective ones. Under unrestricted commissions, strictly profitable exclusion also raises total welfare, whereas profitable accommodation can still reduce it. The marketplace's access decision therefore need not reveal whether independent agents benefit consumers or society.

The regulatory analysis shows that commission restrictions and access requirements must be considered jointly. Under conventional shopping, a positive commission can improve welfare by discouraging excessive personal search. When delegation becomes sufficiently inexpensive, the optimal policy instead combines a zero commission with mandatory agent access, inducing universal comparison at marginal-cost prices. A commission cap can itself strengthen the marketplace's incentive to block agents, making access requirements important for realizing the gains from inexpensive comparison. More broadly, the benefits of shopping automation depend on how marketplaces adjust the prices and terms of the transactions they continue to intermediate.

\clearpage
\appendix
\section{Proofs}
\begin{proof}[\textbf{Proof of Lemma~\ref{lem:sellers}}] We verify the seller pricing continuation, derive the auction payment, and establish the price and quantity properties stated in Lemma~\ref{lem:sellers}.

\begin{enumerate}[label=(\roman*),leftmargin=*,itemsep=0.35em]
\item \emph{Pricing equilibrium.} Fix $x\in(0,1)$ and $0\leq t<\bar p-c$. Since at least two non-sponsored sellers compete for comparison demand, a profile in which they all charge $c+t$ is a Nash equilibrium among these sellers. Raising the price loses their comparison demand, while undercutting yields a negative margin. Given these rival prices, the sponsored seller earns a positive margin only from consumers following its listing. It therefore maximizes $(1-f)(1-x)(p-c-t)D(p)$ and uniquely chooses $P(c+t)>c+t$. It cannot gain by undercutting the non-sponsored sellers. This establishes \eqref{eq:pricing}. At $x=0$ or $x=1$, the selected prices are the continuous extensions of this equilibrium, with the same no-deviation property.

\item \emph{Auction equilibrium.} At these prices the sponsored seller's operating profit is $(1-x)(1-f)[P(c+t)-c-t]D(P(c+t))$, and each non-sponsored seller earns zero. The incremental value of winning the sponsored position is therefore $V(t,x)$ in \eqref{eq:auction}. Bidding this value is weakly dominant in the second-price auction. Since sellers have the same value, the payment equals $V(t,x)$ and all sellers earn zero net profit.

\item \emph{Comparative statics and boundary cases.} The monopoly seller's first-order condition is $D(P)+(P-c-t)D'(P)=0$. Log-concavity implies a strictly negative second-order derivative and hence a unique optimum. Implicit differentiation gives \eqref{eq:pass} and $0<P'(c+t)\leq1$. The non-sponsored price increases one-for-one with $t$. Equation~\eqref{eq:quantity} follows from the allocation of the two populations, and its partial derivative with respect to $x$ is $D(c+t)-D(P(c+t))>0$. For $t\geq\bar p-c$, the selected prices $c+t$ generate zero demand. Any lower price with positive demand lies below effective marginal cost, so no seller can profitably deviate. Bids and payoffs are then zero.

\end{enumerate}

Because the specified prices are best responses and truthful bids transfer the winner's incremental operating profit to the marketplace, the continuation satisfies the equilibrium conditions of Lemma~\ref{lem:sellers}.
\end{proof}

\begin{proof}[\textbf{Proof of Lemma~\ref{lem:marketplace}}] We show that the marketplace has a unique optimal surcharge $T(x)$, that $T$ increases with the comparison share, and that the resulting prices satisfy the ordering in \eqref{eq:order}.

\begin{enumerate}[label=(\roman*),leftmargin=*,itemsep=0.35em]
\item \emph{Revenue and endpoint optima.} Substituting the auction payment and transaction commissions into marketplace profit gives \eqref{eq:revenue}. The sponsored-price first-order condition implies
\[
R_{\mathrm S}'(t)=tD'(P(c+t))P'(c+t)<0\qquad (0<t\leq m),
\]
while $R_{\mathrm C}(t)=tD(c+t)$ is uniquely maximized at $m$. Thus $R_{\mathrm S}(0)=R_{\mathrm C}(m)=M$, and any $t>m$ is dominated by $m$.

\item \emph{Strict concavity and interiority.} The curvature restriction \eqref{eq:curvature} gives $R_{\mathrm S}''(t)<0$ on $(0,m)$. Log-concavity gives $R_{\mathrm C}''(t)=2D'(c+t)+tD''(c+t)<0$ there. To see the latter, $-D'/D$ is nondecreasing and the monopoly condition gives $-mD'(c+m)/D(c+m)=1$, so $-tD'(c+t)/D(c+t)\leq1$ for $t\leq m$. Consequently,
\[
R_{\mathrm C}''(t)\leq D'(c+t)\left[2+\frac{tD'(c+t)}{D(c+t)}\right]<0.
\]
The marketplace's objective is therefore strictly concave on $[0,m]$. For $0<x<1$, its derivatives at zero and $m$ have signs $R_t(0,x)=xD(c)>0$ and $R_t(m,x)=(1-x)R_{\mathrm S}'(m)<0$. Hence $T(x)\in(0,m)$ is unique, and the first-order condition is \eqref{eq:foc}. At the endpoints, $T(0)=0$ and $T(1)=m$.

\item \emph{Monotonicity and prices.} Continuity of $T$ follows from the maximum theorem. Implicit differentiation of the interior first-order condition gives \eqref{eq:Tprime}. Its denominator is positive by strict concavity and its numerator is positive because $R_{\mathrm C}'(t)>0>R_{\mathrm S}'(t)$ on $(0,m)$. Thus $T'(x)>0$, and both equilibrium seller prices increase with $x$. The strict price ordering \eqref{eq:order} follows from $0<T(x)<m$, $P(c)=p^m$, and $P(c+t)>c+t$.

\end{enumerate}

Strict concavity makes the first-order condition sufficient, while the positive derivative of its solution transfers directly to both posted prices and their ordering.
\end{proof}

\begin{proof}[\textbf{Proof of Lemma~\ref{lem:convexity}}] We establish strict convexity of optimized marketplace profit and identify its unique interior minimum and equal endpoint values.

\begin{enumerate}[label=(\roman*),leftmargin=*,itemsep=0.35em]
\item \emph{Strict convexity.} By its definition, $R^*$ is convex as the pointwise maximum of functions affine in $x$. It is strictly convex because distinct shares have distinct unique maximizers $T(x)$. Indeed, equality in the convexity inequality at two distinct shares would require one surcharge to maximize the objective at both shares, contradicting the strict increase of $T$.

\item \emph{The minimum and endpoint values.} The envelope theorem gives \eqref{eq:env}, and on $(0,1)$,
\[
R^{*\prime\prime}(x)=\big[R_{\mathrm C}'(T(x))-R_{\mathrm S}'(T(x))\big]T'(x)>0.
\]
The right derivative at zero equals $-M$, while the left derivative at one equals $M-R_{\mathrm S}(m)>0$. Thus $R^*$ has a unique minimum $x_R\in(0,1)$. Since the two revenue functions have different unique maximizers, $R^*(x)<M$ at every interior share and $R^*(0)=R^*(1)=M$.

\end{enumerate}

Since the envelope derivative crosses zero once from below and the objective lies strictly below $M$ at interior shares, the minimum is unique and both endpoint profits equal $M$.
\end{proof}

\begin{proof}[\textbf{Proof of Proposition~\ref{prop:search}}] We prove existence and uniqueness of the baseline comparison share and of aggregate shopping outcomes in each of the three agent-cost regimes.

\begin{enumerate}[label=(\roman*),leftmargin=*,itemsep=0.35em]
\item \emph{Baseline fixed point.} The pricing and commission outcomes are uniquely determined by Lemmas~\ref{lem:sellers} and \ref{lem:marketplace} at each comparison share. Equation~\eqref{eq:deltaprime} implies that $B(x)=\Delta(T(x))$ is continuous and strictly decreasing. Without agents, $H(B(x))-x$ is continuous and strictly decreasing, nonnegative at zero and nonpositive at one. It consequently has the unique zero $b$ in \eqref{eq:baseline}.

\item \emph{High agent cost.} Under access, an equilibrium comparison share must belong to $\mathcal X_A(T(x))$ in \eqref{eq:adoption}. If $k_A\geq B(b)$, the share $b$ satisfies this correspondence. A share above $b$ would require $x=H(B(x))<b$, while a share below $b$ would require at least $H(B(x))>b$ consumers to compare. Hence $x^{\mathrm U}=b$, and continuity of $H$ implies zero adoption.

\item \emph{Low agent cost.} If $k_A\leq B(1)$, the share one is consistent with consumer choices. For every $x<1$, $B(x)>k_A$ forces universal comparison, ruling out a smaller equilibrium share. Thus $x^{\mathrm U}=1$ and $t^{\mathrm U}=T(1)=m$.

\item \emph{Intermediate agent cost and uniqueness.} Finally, if $B(1)<k_A<B(b)$, strict monotonicity gives a unique $x^{\mathrm U}\in(b,1)$ with $B(x^{\mathrm U})=k_A$. At this share, $H(k_A)\leq b<x^{\mathrm U}$ consumers search personally and the indifferent consumers can supply the remaining $x^{\mathrm U}-H(k_A)$ through adoption. At any lower share, $B(x)>k_A$ forces universal comparison, while at any higher share, $B(x)<k_A$ makes personal search the only comparison method and requires the baseline fixed point. This proves uniqueness of the aggregate comparison share and the formulas in Proposition~\ref{prop:search}. Individual identities among indifferent adopters need not be unique. Inversion of $B$ yields \eqref{eq:searchresponse}, and the seller and marketplace outcomes follow from the two lemmas.

\end{enumerate}

The consumer-choice correspondence therefore has one consistent aggregate share in each cost regime, and the unique pricing continuation determines the associated commission and prices.
\end{proof}

\begin{proof}[\textbf{Proof of Proposition~\ref{prop:block}}] We show that exclusion is profitable precisely on the stated comparison-share interval, derive its agent-cost bounds, and verify the power-demand formulas used in the access discussion.

\begin{enumerate}[label=(\roman*),leftmargin=*,itemsep=0.35em]
\item \emph{Profit comparison and recovery threshold.} The marketplace compares $R^*(x^{\mathrm U})$ with $R^*(b)$. If $b\geq x_R$, optimized profit strictly increases for $x>b$, so exclusion is never strictly preferred. If $b<x_R$, strict convexity, the unique minimum, and $R^*(1)=M\geq R^*(b)$ imply a unique recovery share $\widehat x_R(b)\in(x_R,1]$ satisfying \eqref{eq:recoverR}. Profit lies strictly below its baseline level exactly when $b<x^{\mathrm U}<\widehat x_R(b)$.

\item \emph{Agent-cost thresholds.} Applying the strictly decreasing function $B$ to these endpoints gives the cost interval \eqref{eq:costblock}. Equality of shares and equality of profits at the recovery share give the stated indifference cases. Implicit differentiation of \eqref{eq:recoverR} yields $\widehat x_R'(b)=R^{*\prime}(b)/R^{*\prime}(\widehat x_R(b))<0$ for $0<b<x_R$.

\item \emph{Curvature and optimized profit.} For demand \eqref{eq:power}, the sponsored-price formula and the definitions of $\bar v$, $\eta$, $\gamma$, $\rho$, and $J(x)$ are given in Section~\ref{sec:commissions}. Direct differentiation gives
\[
R_{\mathrm S}''(t)=-(r+1)\rho(\bar v-t)^{r-2}(\bar v-rt)<0\qquad(0<t<m),
\]
verifying \eqref{eq:curvature}. The first-order condition for \eqref{eq:Rpower} gives $T(x)$ in \eqref{eq:Tpower}. Substituting this optimal surcharge into \eqref{eq:Rpower} yields
\begin{equation}
R^*(x)=\frac{J(x)}{r}(\bar v-T(x))^{r+1}.
\label{eq:RstarPower}
\end{equation}

\item \emph{The profit minimum.} Equating $R_{\mathrm S}(T(x))$ and $R_{\mathrm C}(T(x))$ gives $(1-\rho)T(x)=\gamma(1-\eta)\bar v$. Using \eqref{eq:Tpower} and $(r+1)(1-\eta)=1$ gives
\begin{equation}
x_R=\frac{\gamma\rho}{(1-\rho)(1-\gamma)}.
\label{eq:xRpower}
\end{equation}

\item \emph{Linear-demand recovery.} For $r=1$, \eqref{eq:RstarPower} simplifies to $R^*(x)=\bar v^2(1+x)^2/[4(1+3x)]$. Solving $R^*(x)=R^*(b)$ for the root greater than $x_R=1/3$ gives
\begin{equation}
\widehat x_R(b)=\frac{1-b}{1+3b},\qquad 0\leq b<\frac13.
\label{eq:linearcross}
\end{equation}

\end{enumerate}

Strict convexity identifies the unique recovery share, and the monotonicity of $B$ converts the associated profit loss into the agent-cost interval in Proposition~\ref{prop:block}. The power-demand expressions give the stated illustrations.
\end{proof}

\phantomsection\label{app:welfarecalc}
\begin{proof}[\textbf{Proof of Proposition~\ref{prop:adoption}}] We establish the individual welfare loss during partial diffusion, the full-comparison welfare formulas, and the conditions for recovery relative to the baseline.

\begin{enumerate}[label=(\roman*),leftmargin=*,itemsep=0.35em]
\item \emph{Partial diffusion.} In the partial-diffusion regime, \eqref{eq:searchsolution} implies $\Delta(t^{\mathrm U})=k_A$ and $t^{\mathrm U}>t^{\mathrm B}$. Therefore the additional agent option is exactly tied with sponsorship at the access surcharge, and \eqref{eq:UA} reduces to $U_A(k,t^{\mathrm U})=U_B(k,t^{\mathrm U})$. Both arguments of the maximum defining $U_B$ strictly decrease with $t$, so $U_B(k,t^{\mathrm U})<U_B(k,t^{\mathrm B})$ for every $k$. The argument also applies at $k_A=B(1)$ when $b<1$. As $k_A$ falls in the interior regime, $t^{\mathrm U}=\Delta^{-1}(k_A)$ rises strictly, giving the monotonic consumer-welfare result.

\item \emph{Full comparison and shopping costs.} At universal comparison, each consumer pays $p^m$ and uses the less costly comparison method. This gives \eqref{eq:fullutility}. Tonelli's theorem and the identity $\min\{k,k_A\}=\int_0^{k_A}\mathbf 1\{k>v\}\,\dd v$ imply \eqref{eq:fullcost}. Integrating \eqref{eq:fullutility} gives $N^{\mathrm U}=S(p^m)-C_A(k_A)$. Since marketplace profit is $M$ and sellers earn zero net profit, $W^{\mathrm U}=S(p^m)+M-C_A(k_A)$. Subtracting baseline welfare proves the formulas involving $d_N$ and $d_W$. When $b<1$ and $0\leq k_A\leq B(1)$, $H(k_A)\leq H(B(1))\leq b<1$, so $C_A$ increases strictly as $k_A$ increases.

\item \emph{Monotonicity of shopping costs.} Suppose $b<1$. Throughout the full-comparison region, the changes in consumer and total welfare are $d_N-C_A(k_A)$ and $d_W-C_A(k_A)$, respectively. The function $C_A$ is continuous, $C_A(0)=0$, and $C_A'(k_A)=1-H(k_A)>0$ for $0<k_A<B(1)$, because $H(B(1))\leq b<1$. At $k_A=B(1)$ every consumer strictly loses, so $d_N<C_A(B(1))$.

\item \emph{Threshold cases.} For either gap $d\in\{d_N,d_W\}$, the recovery classification follows from comparing $d$ with $C_A(B(1))$. If $d\leq0$, full comparison generates no strictly positive welfare gain over the baseline. If $0<d<C_A(B(1))$, there is a unique $k_d\in(0,B(1))$ with $C_A(k_d)=d$, and welfare exceeds the baseline precisely when $k_A<k_d$. If $d=C_A(B(1))$, welfare equals the baseline at $B(1)$ and exceeds it below that cost. If $d>C_A(B(1))$, welfare exceeds the baseline throughout the full-comparison region. The relation $d_W-d_N=M-R^*(b)\geq0$ implies that total-welfare recovery occurs weakly earlier as agents become cheaper. When $b=1$, the effect of access consists entirely of the nonnegative savings $\int(k-k_A)_+\,\dd H(k)$.

\end{enumerate}

At partial diffusion the agent option is tied with sponsorship at higher prices, so every consumer loses. At full comparison only the real comparison cost changes with $k_A$, and its strict monotonicity gives all recovery cases.
\end{proof}

\begin{proof}[\textbf{Proof of Proposition~\ref{prop:effaccess}}] We prove that strictly profitable exclusion is socially efficient, construct a case of socially inefficient access, and establish the possible welfare loss at private indifference.

\begin{enumerate}[label=(\roman*),leftmargin=*,itemsep=0.35em]
\item \emph{Strict exclusion.} The profit gain from access is $G=R^*(x^{\mathrm U})-R^*(b)$, while its total-welfare gain is $G+N^{\mathrm U}-N^{\mathrm B}$ by \eqref{eq:accessW}. If $G<0$, Proposition~\ref{prop:block} implies $b<x^{\mathrm U}<1$. Proposition~\ref{prop:adoption} then gives $N^{\mathrm U}-N^{\mathrm B}<0$, so total welfare is strictly lower under access.

\item \emph{Inefficient access and private indifference.} For inefficient accommodation, choose $0<b<x_R$ and let $x^{\mathrm U}=\widehat x_R(b)<1$. Here $G=0$ while every consumer strictly loses. By continuity, at comparison shares slightly above this recovery threshold, $G>0$ but $G+N^{\mathrm U}-N^{\mathrm B}<0$. Such shares are attained by agent costs in $(B(1),B(b))$, proving strict inefficient access. Finally, if $b=1$, comparison and the commission remain unchanged under access. For $H(k_A)<1$, agents save a positive amount $\int(k-k_A)_+\,\dd H(k)$ in real shopping costs. The marketplace is indifferent while total welfare strictly favors access.

\end{enumerate}

Thus a negative marketplace gain is accompanied by a negative consumer gain, whereas profit recovery and unchanged comparison can generate the two other welfare rankings.
\end{proof}

\phantomsection\label{app:regcalc}
\begin{proof}[\textbf{Proof of Proposition~\ref{prop:policy}}] We prove that every regulated equilibrium is bounded by the better of conventional shopping and zero-fee universal comparison, establish the unique conventional optimum and agent-cost threshold, and show how the regulator implements the maximizing policy.

\begin{enumerate}[label=(\roman*),leftmargin=*,itemsep=0.35em]
\item \emph{Capped continuations.} Fix $\tau\in[0,m]$. Strict concavity of $R(t,x)$ implies \eqref{eq:cap}. Without agents, the function $H(\Delta(T_\tau(x)))-x$ is continuous and strictly decreasing and therefore has a unique zero. If $\tau\geq t^{\mathrm B}$, the unrestricted fixed point remains feasible. If $\tau<t^{\mathrm B}$, the fixed point has surcharge $\tau$ and comparison share $H(\Delta(\tau))$. Indeed, $H(\Delta(\tau))\geq b$ implies $T(H(\Delta(\tau)))\geq t^{\mathrm B}>\tau$. This proves \eqref{eq:capB}.

Under mandatory access, a comparison share $x$ is feasible precisely when $x\in\mathcal X_A(T_\tau(x))$. The equilibrium surcharge is $\min\{t^{\mathrm U},\tau\}$ as in \eqref{eq:capadoption}. For $\tau>t^{\mathrm U}$ the unrestricted equilibrium is the unique solution. For $\tau\leq t^{\mathrm U}$, a surcharge below $\tau$ would reproduce an unrestricted equilibrium with surcharge below $t^{\mathrm U}$, which is impossible. Thus the cap binds. Since $T$ is strictly increasing, the complete correspondence of comparison shares is
\begin{equation}
\mathcal E_A(\tau)=
\begin{cases}
\{x^{\mathrm U}\},&\tau>t^{\mathrm U},\\
\mathcal X_A(\tau)\cap[T^{-1}(\tau),1],&\tau\leq t^{\mathrm U}.
\end{cases}
\label{eq:capset}
\end{equation}
The intersection is nonempty by monotonicity of $T$ and $\Delta$ and the defining properties of $x^{\mathrm U}$. It can be an interval when $\Delta(\tau)=k_A$. Every selected share under access is weakly greater than the conventional share at the same cap. Otherwise at the smaller access share the mass choosing personal search alone would exceed that share, contradicting individual optimality. These observations prove the equilibrium characterizations used below, including the possible multiplicity of aggregate comparison shares under a binding cap.

\item \emph{The conventional welfare benchmark.} At a given surcharge, gross total surplus from an individual purchase at price $p$ is $V(p)=S(p)+(p-c)D(p)$. Hence the gross gain from a comparison purchase is $E(t)=V(c+t)-V(p_{\mathrm S}(t))$, as in \eqref{eq:fixedfeeW}. Integrating over the types who search personally gives \eqref{eq:regulatedWb}. Every $t\in[0,t^{\mathrm B}]$ is implementable under exclusion by imposing the cap $\tau=t$, which proves \eqref{eq:bestBreg}.

\item \emph{Welfare of partial agent adoption.} Suppose a regulated access equilibrium has partial agent adoption. It must satisfy $k_A=\Delta(t)$, and $x\in[H(k_A),1]$. Consumers' net utilities then coincide with those under conventional shopping at the same surcharge. Relative to conventional shopping, a mass $x-H(k_A)$ switches from sponsorship to agent comparison, generating gross surplus $E(t)$ per switch at real cost $k_A$. Consequently,
\[
\mathcal W_A(t,x)-\mathcal W_B(t)
=[x-H(k_A)](E(t)-k_A)
=[x-H(k_A)]\big[R_{\mathrm C}(t)-R_{\mathrm S}(t)\big],
\]
which is \eqref{eq:partialRegW}.

\item \emph{The global welfare bound.} If $R_{\mathrm C}(t)\geq R_{\mathrm S}(t)$, completing universal comparison at the same surcharge weakly increases welfare. At full comparison welfare is $V(c+t)-C_A(k_A)\leq V(c)-C_A(k_A)=W_A^0(k_A)$. Since $k_A=\Delta(t)\leq\Delta(0)$, this universal-comparison outcome is implementable at a zero cap, with equality at $t=0$.

If $R_{\mathrm C}(t)<R_{\mathrm S}(t)$ and $t\leq t^{\mathrm B}$, partial adoption yields no more welfare than $\mathcal W_B(t)\leq W_B^{\mathrm{opt}}$. If instead $t>t^{\mathrm B}$, a capped equilibrium charging $t$ must have $T(x)\geq t> T(b)$ and therefore $x>b$. Since $R_{\mathrm C}(t)<R_{\mathrm S}(t)$, increasing $x$ reduces marketplace revenue at this surcharge, and
\[
R(t,x)\leq R(t,b)\leq R(t^{\mathrm B},b)=R^*(b).
\]
At partial adoption, net consumer surplus equals $N_B(t)$, which is strictly less than $N_B(t^{\mathrm B})$ because both original shopping payoffs decline with the surcharge. Thus
\[
\mathcal W_A(t,x)=N_B(t)+R(t,x)
<N_B(t^{\mathrm B})+R^*(b)=\mathcal W_B(t^{\mathrm B})\leq W_B^{\mathrm{opt}}.
\]
This proves that partial agent diffusion cannot strictly outperform both candidate policies. Equilibria without agent adoption coincide with conventional shopping and have surcharge at most $t^{\mathrm B}$. Equilibria with universal comparison are bounded by $W_A^0(k_A)$ because all purchases occur at $c+t$ and all consumers incur $\min\{k,k_A\}$. Therefore every regulated allocation has welfare at most $\max\{W_B^{\mathrm{opt}},W_A^0(k_A)\}$ whenever the zero-cap universal-comparison outcome is feasible.

\item \emph{Unique conventional optimum.} Consider the parameterization in the paragraph preceding Proposition~\ref{prop:policy}, with $H(k)=\min\{(k/\kappa)^\nu,1\}$, $\nu>0$, and $\kappa>\Delta(0)$. Throughout $[0,t^{\mathrm B}]$, $H(\Delta(t))=(\Delta(t)/\kappa)^\nu<1$. Put
\[
a_r=\frac{r^r}{(r+1)^{r+1}}=\frac{\gamma}{r+1},
\qquad t_R=\frac{a_r\bar v}{1-ra_r}.
\]
The equality $R_{\mathrm C}(t_R)=R_{\mathrm S}(t_R)$ defines $t_R\in(0,m)$. Substituting power demand into \eqref{eq:regulatedFOC} and using $H'(k)=\nu H(k)/k$ gives
\begin{equation}
\mathcal W_B'(t)
=(\bar v-t)^{r-1}\left\{
[r+\nu(r+1)]H(\Delta(t))[a_r\bar v-(1-ra_r)t]
-ra_r(\bar v+rt)
\right\}.
\label{eq:regpowerderiv}
\end{equation}

For $0\leq t<t_R$, the factor $H(\Delta(t))[a_r\bar v-(1-ra_r)t]$ is strictly decreasing, while $ra_r(\bar v+rt)$ is strictly increasing. For $t\geq t_R$, the expression in braces is strictly negative. It follows that $\mathcal W_B$ has a unique maximizer on $[0,t^{\mathrm B}]$. In particular,
\[
t^*=0\quad\Longleftrightarrow\quad
H(\Delta(0))\leq\frac{r}{r+\nu(r+1)}.
\]

Otherwise, let $\widehat t\in(0,t_R)$ be the unique root of
\begin{equation}
H(\Delta(t))=
\frac{ra_r(\bar v+rt)}{
[r+\nu(r+1)][a_r\bar v-(1-ra_r)t]}.
\label{eq:regpowerroot}
\end{equation}
Then $t^*=\min\{\widehat t,t^{\mathrm B}\}$. In every case $t^*<t_R$, so $R_{\mathrm S}(t^*)>R_{\mathrm C}(t^*)$.

\item \emph{Critical agent cost.} Under $\kappa>\Delta(0)$, a positive mass of consumers follows sponsorship at a zero surcharge, and $W_B^{\mathrm{opt}}<S(c)$. Let $H_0=H(\Delta(0))<1$. At zero surcharge, \eqref{eq:regulatedWb} gives
\[
S(c)-\mathcal W_B(0)
=(1-H_0)E(0)+\int_0^{\Delta(0)}k\,\dd H(k),
\]
where $E(0)=\Delta(0)-M$. Meanwhile
\[
C_A(\Delta(0))
=\Delta(0)(1-H_0)+\int_0^{\Delta(0)}k\,\dd H(k).
\]

Subtracting yields
\[
C_A(\Delta(0))-[S(c)-\mathcal W_B(0)]
=M(1-H_0)>0.
\]
Because $W_B^{\mathrm{opt}}\geq\mathcal W_B(0)$, we obtain
\[
0<S(c)-W_B^{\mathrm{opt}}<C_A(\Delta(0)).
\]

The function $C_A$ is continuous and strictly increasing over $[0,\Delta(0)]$, so there exists a unique $k_A^*\in(0,\Delta(0))$ satisfying
\[
C_A(k_A^*)=S(c)-W_B^{\mathrm{opt}}.
\]
For every $k_A\leq k_A^*$, a zero commission and mandatory access induce universal comparison because $k_A<\Delta(0)$. The resulting welfare is $W_A^0(k_A)$, which strictly decreases with agent cost on this interval. The preceding dominance argument therefore identifies the optimal welfare as $\max\{W_A^0(k_A),W_B^{\mathrm{opt}}\}$ for every agent cost, with the former implementable whenever it is the larger value.

\item \emph{Implementing the optimum.} If $k_A<k_A^*$, universal comparison at a zero surcharge yields strictly more welfare than conventional shopping and dominates every partial-adoption outcome. Mandatory access implements it.

If $k_A>k_A^*$, the conventional policy with cap $\tau=t^*$ is optimal. The conventional continuation charges $t^*$, since $t^*\leq t^{\mathrm B}$. Under access at this cap, the surcharge is also $t^*$, and comparison is weakly greater than without agents. Since $R_{\mathrm S}(t^*)>R_{\mathrm C}(t^*)$, any increase in comparison strictly reduces the marketplace's profit. The marketplace thus excludes agents whenever access would expand comparison, implementing the conventional allocation without an access mandate.

At $k_A=k_A^*$, the two policies give equal total welfare. This establishes Proposition~\ref{prop:policy}, including the optimality of the access requirement in the low-cost regime and the absence of a strictly superior partial-diffusion policy.

\end{enumerate}

The upper bound holds for every regulated continuation. The two policies attain it on opposite sides of the unique threshold, and the marketplace's exclusion incentive implements the conventional allocation when agents are costly.
\end{proof}

\newpage
\bibliographystyle{apalike}
\bibliography{references}
\end{document}